\documentclass[aps, prd, onecolumn, tightenlines, notitlepage, superscriptaddress, nofootinbib, preprintnumbers, floatfix,showkeys,11pt]{revtex4-2}

\usepackage[utf8]{inputenc}
\usepackage[T1]{fontenc}

\usepackage{amsmath,amssymb,bm}

\usepackage{graphicx,array,booktabs}
\usepackage[export]{adjustbox}
\usepackage{caption,subcaption}
\usepackage{ragged2e}
\DeclareCaptionJustification{justified}{\justifying}

\usepackage[normalem]{ulem}
\usepackage{url}
\usepackage{comment}
\usepackage{appendix}
\usepackage{xspace}
\usepackage{textgreek}

\usepackage{xcolor}

\setcitestyle{numbers,sort&compress}
\usepackage{hyperref}
\usepackage{orcidlink}
\usepackage[capitalise]{cleveref}

\definecolor{mediumred-violet}{rgb}{0.73, 0.2, 0.52}
\hypersetup{colorlinks=true,citecolor=mediumred-violet,linkcolor=mediumred-violet,urlcolor=mediumred-violet}

\def\d{\mathrm{d}}

\definecolor{cMono}{HTML}{383737}
\definecolor{cLNa}{HTML}{F07C50}
\definecolor{cLNb}{HTML}{D7263D}
\definecolor{cLNc}{HTML}{7F0D16}
\definecolor{cBBN}{HTML}{8F8F8F}
\definecolor{cGW}{HTML}{BFBFBF}
\definecolor{cLNo}{HTML}{E0A526}
\definecolor{cPL}{HTML}{72A1E5}
\definecolor{cBandA}{HTML}{595959}
\definecolor{cBandB}{HTML}{A6A6A6}

\usepackage{float}
\begin{document}

\title{\Large Dark matter from rotating primordial black holes: \\ extended mass distributions and superradiance}

\author{Valentina De Romeri~\orcidlink{0000-0003-3585-7437}}
\email{deromeri@ific.uv.es}
\affiliation{Instituto de F\'{i}sica Corpuscular (IFIC), CSIC‐Universitat de Val\`encia, E-46980 Valencia, Spain}
\author{Anish Ghoshal~\orcidlink{0000-0001-7045-302X}}
\email{a.ghoshal@sussex.ac.uk}
\affiliation{Department of Physics and Astronomy, University of Sussex, United Kingdom}
\author{Agnese Tolino~\orcidlink{0009-0003-3278-0902}}
\email{atolino@ific.uv.es}
\affiliation{Instituto de F\'{i}sica Corpuscular (IFIC), CSIC‐Universitat de Val\`encia, E-46980 Valencia, Spain}

\keywords{Kerr primordial black holes, superradiance, Hawking radiation, DM gravitational production}

\begin{abstract}
Light primordial black holes (PBHs) that evaporate before Big Bang Nucleosynthesis can produce purely gravitationally interacting dark matter (DM) through Hawking radiation and, if they rotate and the DM is bosonic, through superradiant instabilities that convert part of their spin into bound DM clouds. Previous studies of this interplay assumed a monochromatic PBH population, whereas realistic formation scenarios generically predict extended mass distributions. We go beyond this approximation by consistently
evolving the masses, spins and superradiant clouds of lognormal and power law PBH populations together with the radiation bath and gravitational UV freeze-in, for both scalar and vector DM. We show that, at fixed peak mass and initial abundance, the monochromatic approximation can overestimate or underestimate the final DM abundance by several orders of magnitude. Extended populations tend to enhance DM production when their light or heavy tail lies in the superradiant window, but suppress it when the peak lies inside the window and part of the distribution falls outside it. As a result, the superradiant feature in the parameter space broadens and extends to lighter peak masses for wider distributions. 
\end{abstract}

\maketitle

\section{Introduction}
\label{sec:intro}

The gravitational evidence for dark matter (DM)~\cite{Cirelli:2024ssz, Bertone:2004pz} is firmly established~\cite{Planck:2018vyg}, yet its nature and production history remain unknown.
A particularly minimal possibility is that DM interacts with the visible sector only through gravity. In this case, conventional thermal production mechanisms such as freeze-out are unavailable, and the observed abundance must be generated purely through gravitational interactions in the early Universe, such as gravitational particle production during and after inflation or graviton-mediated freeze-in from the thermal bath~\cite{Chung:1998zb, Garny:2015sjg, Tang:2017hvq, Bernal:2018qlk, Kolb:2023ydq}.
Primordial black holes (PBHs)~\cite{Carr:1975qj, Hawking:1971ei, Carr:1974nx, Escriva:2022duf, Byrnes:2025tji} provide a natural framework for such gravitational production. Beyond serving as a DM candidate themselves~\cite{Carr:2021bzv, Carr:2026hot, Green:2020jor}, they can also act as sources of particle DM through their evaporation: PBHs lighter than $\sim 10^9\,$g evaporate before Big Bang Nucleosynthesis (BBN) and can leave behind a population of stable particles that accounts for the observed DM~\cite{Lennon:2017tqq, Baldes:2020nuv, Gondolo:2020uqv, Bernal:2020bjf, Masina:2021zpu, Cheek:2021odj}.

Since such light PBHs are largely inaccessible to direct astrophysical probes, the DM relic abundance, together with dark radiation and gravitational-wave (GW) signatures, is one possible way to test their properties. The resulting abundance depends on the PBH masses and spins, but also on the thermal history: evaporation heats the plasma and dilutes relics produced earlier, while gravitational freeze-in is dominated by the highest temperatures of the bath. 
Different mechanisms can therefore give the same present-day abundance while depending on different parts of the early thermal history~\cite{Hooper:2019gtx, Cheek:2021cfe, Bernal:2020ili}.

Two gravitational channels can source DM from an evaporating PBH. The first, \textit{Hawking radiation} (HR)~\cite{Hawking:1975vcx, Hawking:1974rv}, emits all kinematically accessible species with a spectrum set by the horizon temperature and, for a rotating (Kerr) black hole, by its angular velocity and mode-dependent graybody factors. The second, \textit{superradiance} (SR)~\cite{Brito:2015oca}, is only available to bosonic DM around rotating PBHs: bosonic quasi-bound states satisfying $\omega < m\Omega_H$, with $\omega$ the mode frequency, $m$ its azimuthal number and $\Omega_H$ the horizon angular velocity, extract rotational energy and angular momentum from the black hole and grow exponentially into a bound cloud. The process is controlled by the gravitational coupling $\alpha \equiv GM\mu$, with $M$ and $\mu$ the PBH and DM masses. For PBHs lighter than $10^9\,$g, efficient growth before evaporation favors heavy DM, $\mu \gtrsim 10^2-10^3\,$GeV, with the precise range depending on the spin and the level. In addition, DM is unavoidably produced by gravitational ultraviolet (UV) freeze-in from the Standard Model (SM) bath~\cite{Garny:2015sjg, Tang:2017hvq, Bernal:2018qlk}. This channel is relevant for the lightest PBHs, formed at the highest temperatures, and must be included consistently with the entropy injected by evaporation.

Superradiance from astrophysical black holes is a well-established probe of ultralight bosons~\cite{Brito:2017zvb, Cardoso:2018tly, Siemonsen:2022ivj}. In the context of DM production from light PBHs, its interplay with Hawking emission was first studied for scalar DM in Ref.~\cite{Bernal:2022oha}, which found that superradiance can enhance the relic abundance relative to Hawking emission alone, for near-extremal spins.
Ref.~\cite{March-Russell:2022zll} considered scalar and vector DM and argued that the superradiant cloud may survive PBH evaporation as a micro-boson star. More recently, Ref.~\cite{Jia:2025vqn} included a second superradiant level and GW depletion of the cloud, finding that for vector DM, whose leading instability grows parametrically faster~\cite{Baryakhtar:2017ngi}, superradiance can even suppress the relic abundance below the Hawking-only value.
Related studies include axion DM in the presence of evaporating PBHs~\cite{Bernal:2021yyb}, superradiant production of axion-like particles~\cite{Manno:2025dhw}, axion clouds triggered by the spin-up
of PBHs through Hawking emission of lighter axions~\cite{Calza:2023rjt}, superradiant leptogenesis~\cite{Ghoshal:2023fno}, and dark radiation from Kerr PBHs~\cite{Jia:2026psi}.

So far, superradiant DM production from PBHs has only been studied for monochromatic populations. This assumption, however, is not generic: PBH formation scenarios usually disfavor a single formation mass~\cite{Carr:1975qj}. Critical collapse near horizon re-entry~\cite{Kuhnel:2015vtw}, the softening of the equation of state during the QCD transition~\cite{Franciolini:2022tfm}, and the shape of the enhanced inflationary power spectrum~\cite{Tada:2023pue, Clesse:2015wea, Kannike:2017bxn} all lead to extended mass functions, in terms of which PBH constraints have been revisited (see, e.g.,~\cite{Green:2016xgy, Kuhnel:2017pwq, Carr:2017jsz}). For Hawking emission alone, extended mass and spin distributions and their consequences for DM production have been studied in Ref.~\cite{Cheek:2022mmy}, and their impact on dark radiation,
including superradiant Hawking emission, in Ref.~\cite{Toghrai:2026qxh}; neither considers the growth of bound clouds. 
Below PBH domination, the population yield is the average of the
single-PBH yield over the mass distribution, but it cannot be obtained by averaging relic abundances from separately evolved monochromatic cosmologies, which have different formation temperatures and, once PBHs dominate, different entropy histories; the population must therefore be evolved within a common cosmological background. For superradiance, the yield is set by the overlap of the mass distribution with the superradiant windows, weighted by the yield of each mass: at fixed peak mass, the tail of a distribution can reach levels that are not unstable for the monochromatic population, while a broad distribution can also place most of its weight outside the windows.
Accurate Kerr graybody factors are equally important, as a recently identified issue in a widely used implementation leads to an overestimate of superradiant amplification in Hawking emission near extremal spin~\cite{Arbey:2025dnc,Arbey:2026koc}.

In this work, we address this gap by extending the study of gravitational DM production through Hawking emission and superradiance from monochromatic to extended PBH populations. We evolve the PBH mass distribution, the spin of each mass bin and the superradiant clouds under the combined action of Hawking emission and superradiance, together with the SM bath and gravitational freeze-in, for both scalar and vector DM. The Hawking emission is computed with a private code based on \texttt{FRISBHEE}/\texttt{ULYSSES}~\cite{Cheek:2022mmy,
Granelli:2020pim}, with Kerr graybody factors that include the finite mass of the bosonic DM. Since the initial PBH spin is strongly model-dependent (see, e.g.,~\cite{Flores:2021tmc, Eroshenko:2021sez, He:2019cdb}), we assign all PBHs in a population the same initial spin and consider two benchmarks, $a_{\star,{\rm in}} = 0.7$ and $0.999$, which probe qualitatively different superradiant regimes. 
We first benchmark the calculation against monochromatic results~\cite{Bernal:2022oha, Jia:2025vqn}, and then consider extended (lognormal and power law) mass distributions, quantifying how they modify the initial PBH abundance needed to reproduce the observed DM density, the superradiant enhancement, and the relevant constraints. Throughout, we neglect GW depletion and reabsorption of the superradiant clouds, so that our results provide an upper estimate of the superradiant contribution.
Within this approximation, we show when the monochromatic treatment overestimates or underestimates DM production, and relate these differences to the overlap of the mass distribution with the superradiant windows and to the entropy injected by the population. Together, these results quantify the extent to which the monochromatic approximation can be relied upon when assessing gravitational production of DM from rotating PBHs.

We use natural units $\hbar = c = k_B = 1$ and metric signature $(-,+,+,+)$ throughout, while keeping Newton's constant $G$ explicit.
The paper is structured as follows. In Sec.~\ref{sec:kerrPBH} we review the physics of a single rotating PBH: the Kerr geometry, Hawking emission, and the superradiant instability of massive scalar and vector fields. In Sec.~\ref{sec:population} we extend this description to PBH populations with extended mass distributions, specify the initial conditions and present the coupled evolution equations for the PBHs, the SM bath and the DM. In Sec.~\ref{sec:results} we present our results for scalar and vector DM, and we conclude in Sec.~\ref{sec:conclusion}.

\section{Rotating primordial black holes: Hawking emission and superradiance}
\label{sec:kerrPBH}

In this section, we review the physics of a single rotating PBH. We first summarize the Kerr geometry and the Hawking emission of a Kerr black hole, and then discuss the superradiant instabilities that massive bosonic fields can develop around it. 

\subsection{Kerr black holes and Hawking emission}
\label{subsec:pbh_hawking}

For an uncharged rotating black hole of mass $M$ and angular momentum $J$, the metric is Kerr. In Boyer--Lindquist coordinates ($t, r, \theta, \phi$) and signature $(-,+,+,+)$, the Kerr metric reads

\begin{equation}
	\d s^2 = -\frac{\Delta}{\Sigma} \left(\d t - a \sin^2\theta \, \d \phi\right)^2
	       + \frac{\Sigma}{\Delta} \, \d r^2
	       + \Sigma \, \d \theta^2
	       + \frac{\sin^2\theta}{\Sigma} \left[ (r^2 + a^2)\,\d\phi - a \, \d t \right]^2\, .
	\label{eq:Kerr_metric}
\end{equation}
Here $a\equiv J/M$ is the Kerr rotation parameter, which has dimensions of length. The metric functions are $\Delta \equiv r^2-2GMr+a^2$, whose roots $r_\pm = GM \pm \sqrt{G^2M^2-a^2}$ give the outer and inner horizons, respectively, and $\Sigma \equiv r^2+a^2\cos^2\theta$.

We use the dimensionless spin parameter
\begin{equation}
a_\star \equiv \frac{a}{G M}
= \frac{J}{G M^2},
\label{eq:astar}
\end{equation}
which satisfies $0\leq a_\star\leq1$. The outer event horizon at $r_+$ rotates with angular velocity
\begin{equation}
\Omega_H \equiv \frac{a}{r_+^2+a^2} = \frac{a_\star}{2G M \left(1+\sqrt{1-a_\star^2}\right)} \, .
\label{eq:OmegaH}
\end{equation}
For the purposes of this work, a Kerr PBH is hence completely specified by its mass $M$ and angular momentum $J$, or equivalently by $M$ and $a_\star$. 

Hawking emission~\cite{Hawking:1974rv,Hawking:1975vcx} causes PBHs to lose mass and angular momentum.
The Hawking temperature of a Kerr PBH is
\begin{equation}
    T_{\rm PBH} = \frac{1}{4 \pi G M } \frac{\sqrt{1 - a_{\star}^2}}{1 + \sqrt{1 - a_\star^2}} \, ;
\end{equation}
it decreases with increasing spin and approaches zero in the extremal limit $a_\star\rightarrow1$. Rotation nevertheless affects the Hawking spectrum non-trivially through the angular velocity of the horizon and the mode-dependent graybody factors.

The primary Hawking spectrum gives the direct emission from one PBH, before any decay or fragmentation. For species $i$, $N^i$ is the emitted particle count, $E_i$ is the total particle energy measured at infinity, and $\mu_i$ is the rest mass. The spectrum is a sum over the angular momentum label $\ell$ and its projection $m$ on the spin axis~\cite{Cheek:2021cfe, Page:1976ki},
\begin{equation}
\left.\frac{\d^2 N^i}{\d E_i\,\d t}(M,a_\star)\right|_{\rm prim}
=\sum_{\ell=s_i}^{\infty}\sum_{m=-\ell}^{\ell}\mathcal{N}_{i\ell m}\, ,
\label{eq:dNdE_prim_PBH_Kerr}
\end{equation}
where $\mathcal{N}_{i\ell m}$ is the number emitted in one mode per unit energy and time. For each mode,
\begin{equation}
\mathcal{N}_{i\ell m}=
\frac{g_i\,\Gamma_{s_i}^{\ell m}(M,E_i,\mu_i, a_\star)}
{2\pi\left[\exp\!\left((E_i-m\Omega_H)/T_{\rm PBH}\right)-(-1)^{2s_i}\right]}\, .
\label{eq:Nilm}
\end{equation}
Here, $g_i$ counts the internal degrees of freedom included in the emission model, $s_i$ is the spin of the particle, and $\Gamma_{s_i}^{\ell m}$ is the dimensionless graybody factor, i.e.\ the absorption probability of the mode
$(\ell,m)$, not to be confused with the rates denoted by $\Gamma$ in the rest of the paper. 

The combination $E_i-m\Omega_H$ plays the role of a rotational chemical potential, which favors the emission of co-rotating ($m>0$) modes and of higher-spin species. For bosonic modes with $\mu_i\leq E_i<m\Omega_H$, both the graybody factor and the Bose denominator are negative, so the emitted flux remains positive. These free modes escape to infinity and are part of the Hawking spectrum; they are distinct from the quasi-bound states whose superradiant instability we treat separately in Sec.~\ref{subsec:superradiance}, so that the two contributions are not double counted. The graybody factors are computed with an updated version\footnote{Private communication with Y. Perez-Gonzalez.} of \texttt{FRISBHEE}/\texttt{ULYSSES}~\cite{Cheek:2022mmy, Granelli:2020pim}, which accounts for the finite mass of
the bosonic DM in its emission spectrum\footnote{For vector DM we multiply the massive spin-1 emission rate by $g = 3$, treating the longitudinal polarization like the transverse ones. Polarization-resolved Proca graybody factors have recently been computed in Ref.~\cite{Calza:2026dpr}; we leave their inclusion to future work.}.

The backreaction of the Hawking emission on the black hole's metric causes it to lose mass and angular momentum, at the rate
\begin{align}
\left.\frac{\d M}{\d t}\right|_{\rm HR}
&=-\sum_i\int_{\mu_i}^{\infty}\d E_i\,E_i
\sum_{\ell=s_i}^{\infty}\sum_{m=-\ell}^{\ell}\mathcal{N}_{i\ell m}
\equiv-\frac{\varepsilon_M(M,a_\star)}{G^2M^2}\, ,
\label{eq:dMdt_HR}\\[2mm]
\left.\frac{\d J}{\d t}\right|_{\rm HR}
&=-\sum_i\int_{\mu_i}^{\infty}\d E_i
\sum_{\ell=s_i}^{\infty}\sum_{m=-\ell}^{\ell}m\,\mathcal{N}_{i\ell m}
\equiv-\frac{a_\star\varepsilon_J(M,a_\star)}{GM}\, .
\label{eq:dJdt_HR}
\end{align}
The dimensionless evaporation functions $\varepsilon_M$ and $\varepsilon_J$ depend on mass and spin and can vary across thresholds at which additional species become efficiently emitted. The chain rule applied to Eq.~\eqref{eq:astar} gives
\begin{equation}
\left.\frac{\d a_\star}{\d t}\right|_{\rm HR}
=\frac{1}{GM^2}\left.\frac{\d J}{\d t}\right|_{\rm HR}
-\frac{2a_\star}{M}\left.\frac{\d M}{\d t}\right|_{\rm HR}
=-a_\star\,\frac{\varepsilon_J-2\varepsilon_M}{G^2M^3}\, .
\label{eq:dadt_HR}
\end{equation}
Since $\varepsilon_J>2\varepsilon_M$ for the SM particle content, Hawking emission spins the PBH down faster than it loses mass~\cite{Page:1976ki, Taylor:1998dk}.

\subsection{Superradiance in Kerr black holes}
\label{subsec:superradiance}

We consider two classes of free bosonic fields on the Kerr background: a real scalar $\Psi$ of mass $\mu_S$ and a real vector (Proca) field $A_\mu$ of mass $\mu_V$. Both are uncharged and coupled to the black hole only gravitationally, so that the action is
\begin{equation}
S = \int \d^4x\,\sqrt{-g}\left[\frac{R}{16\pi G} + \mathcal{L}_S + \mathcal{L}_V\right],
\label{eq:action}
\end{equation}
with
\begin{equation}
\mathcal{L}_S = -\frac{1}{2}g^{\mu\nu}\nabla_\mu\Psi\nabla_\nu\Psi - \frac{1}{2}\mu_S^2\Psi^2,~~ \text{and}~~
\mathcal{L}_V = -\frac{1}{4}F_{\mu\nu}F^{\mu\nu} - \frac{1}{2}\mu_V^2 A_\mu A^\mu .
\end{equation}
Here $R$ is the Ricci scalar, $\nabla_\mu$ the covariant derivative, and $F_{\mu\nu}\equiv\nabla_\mu A_\nu-\nabla_\nu A_\mu$. We neglect the cosmological constant, which is irrelevant on the scales considered here. The fields obey the Klein--Gordon and Proca equations,
\begin{equation}
\left( \Box - \mu_S^2 \right)\Psi = 0 \, ,
\qquad
\nabla_\nu F^{\nu\mu} = \mu_V^2 A^\mu \, ,
\label{eq:KG_Proca}
\end{equation}
where $\Box\equiv g^{\mu\nu}\nabla_\mu\nabla_\nu$; the Proca equation implies the Lorenz condition $\nabla_\mu A^\mu=0$.

In what follows, we consider one DM candidate at a time, and $\mu\in\{\mu_S,\mu_V\}$ denotes its mass, while as a subscript or superscript $\mu$ labels spacetime components.
The dynamics of $\Psi$ and $A_\mu$ on this background are shaped by the ergoregion, a region outside the horizon where no static observers exist and states of negative energy, as measured by an observer at infinity, are allowed. This makes it possible to extract energy and angular momentum from the black hole. A bosonic wave of frequency $\omega$ and azimuthal number $m$ is amplified upon scattering whenever~\cite{Brito:2015oca,Zeldovich:1971,Starobinsky:1973,Teukolsky:1974yv, Teukolsky:1972my}
\begin{equation}
0<\omega<m\Omega_H\, .
\label{eq:SR_condition}
\end{equation}
For a massive field, modes with $\omega_R<\mu$ cannot propagate to infinity and are confined near the hole, so that the amplification turns into an instability~\cite{Brill:1972xj, Dolan:2007mj, Frolov:2018ezx}.
These quasi-bound states have complex frequencies $\omega = \omega_R + \mathrm{i}\,\omega_I$ (for a time dependence $e^{-\mathrm{i}\omega t}$), with $\omega_I > 0$ whenever $\omega_R < m\Omega_H$ and $\omega_I<0$ otherwise. At fixed black-hole mass and spin, the occupation number of such a mode $\lambda$ then evolves as $N \propto e^{\Gamma^{\rm SR}_\lambda t}$, with $\Gamma^{\rm SR}_\lambda = 2\omega_I$.

The quasi-bound states form a \textit{gravitational atom}~\cite{Arvanitaki:2014wva, Baumann:2019eav}, controlled by the gravitational fine-structure constant 
\begin{equation}
    \alpha \equiv G M \mu \, ,
    \label{eq:alpha}
\end{equation}
that is the ratio of the gravitational radius $GM$ to the reduced Compton wavelength $1/\mu$. Scalar and vector levels are labeled $|n\ell m\rangle$ and $|n\ell jm\rangle$~\cite{Ferraz:2020zgi, Pani:2012bp, Baumann:2019eav}, with $n$ the principal quantum number, $\ell$ the orbital and $j$ the total angular momentum, and $m$ its projection on the spin axis.
For $\alpha\ll1$ the spectrum is hydrogen-like, $\omega_R\simeq\mu\,(1-\alpha^2/2n^2)$. Approximating $\omega_R\simeq\mu$, Eq.~\eqref{eq:SR_condition} requires
\begin{equation}
a_\star > a_{\star,c}(m,\alpha) \simeq \frac{4m\alpha}{m^2+4\alpha^2}\, ,\qquad 0<\alpha<\frac{m}{2}\, ,
\label{eq:astar_crit}
\end{equation}
where the upper bound follows because the superradiance condition reads $\alpha<m\,GM\Omega_H$, while $GM\Omega_H\leq1/2$ with equality only for $a_\star\to1$; for $\alpha\geq m/2$ no spin satisfies it~\cite{Bernal:2022oha}.  The leading binding-energy correction amounts to $\alpha\to\alpha\,\omega_R/\mu$ in Eq.~\eqref{eq:astar_crit}, a relative shift of the threshold of at most $\alpha^2/2n^2$, i.e.\ $\lesssim 10 \%$ for the levels and couplings of interest, relevant only close to saturation. Once the spin has been reduced to $a_{\star,c}$ the level saturates; below it, the level would be reabsorbed ($\omega_I<0$).
We follow the leading $m=1$ level, $|211\rangle$ for scalars and $|1011\rangle$ for vectors, and the first $m=2$ level, $|322\rangle$ and $|2122\rangle$, which can continue growing after the $m=1$ level has
saturated~\cite{Jia:2025vqn}.

At leading order in $\alpha$, the occupation-number growth rates are~\cite{Detweiler:1980uk, Baumann:2019eav, Jia:2025vqn}\footnote{\ We use the leading-order analytic rates. They agree with numerical results for $\alpha \lesssim 0.1$, and underestimate them near the maximum of the growth rate, by a factor $\lesssim 2$ for scalars and up to $\sim 5$--$10$ for the dominant vector level at high spin~\cite{Baumann:2019eav}. Conversely, neglecting the $\alpha$ dependence of $g_{\ell m}$ overestimates them in the upper half of the windows, without affecting the saturated yields.}
\begin{align}
\Gamma_{211}^{\rm SR} &\simeq \frac{\mu_S}{24}\, \alpha^{8} \left[a_\star - 2\alpha\left(1+\sqrt{1-a_\star^2}\right)\right], \label{eq:G211}\\
\Gamma_{322}^{\rm SR} &\simeq \frac{32\,(1+3a_\star^2)}{885735}\, \mu_S\, \alpha^{12} \left[2a_\star - 2\alpha\left(1+\sqrt{1-a_\star^2}\right)\right], \label{eq:G322}\\
\Gamma_{1011}^{\rm SR} &\simeq 4\, \mu_V\, \alpha^{6} \left[a_\star - 2\alpha\left(1+\sqrt{1-a_\star^2}\right)\right], \label{eq:G1011}\\
\Gamma_{2122}^{\rm SR} &\simeq 4\frac{(1+3a_\star^2)}{864}\, \mu_V\, \alpha^{10} \left[2a_\star - 2\alpha\left(1+\sqrt{1-a_\star^2}\right)\right]. \label{eq:G2122}
\end{align}
For the same black hole and DM mass, the $m=1$ rates give
\begin{equation}
 \frac{\Gamma_{1011}^{\rm SR}}{\Gamma_{211}^{\rm SR}} \simeq \frac{96}{\alpha^2} \, ,
 \label{eq:vector_scalar_rate_ratio}
\end{equation}
so that vector clouds grow much faster and can saturate within the PBH lifetime at smaller $\alpha$, i.e. for lighter PBHs at fixed $\mu$~\cite{Baryakhtar:2017ngi}.

Since each quantum carries energy $\omega_R \simeq \mu$ and angular momentum $m_\lambda$ along the spin
axis~\cite{Brito:2017zvb, Calza:2023rjt, Jia:2025vqn}, the growth of level $\lambda$ changes the PBH mass and spin as
\begin{align}
\frac{\d N_\lambda}{\d t}\bigg|_{\rm SR} &= \Gamma^{\rm SR,+}_\lambda N_\lambda \, , \qquad
\Gamma^{\rm SR,+}_\lambda\equiv\max\!\left(0,\Gamma^{\rm SR}_\lambda\right)\, , \label{eq:dNdt_SR} \\[2mm]
\frac{\d M}{\d t}\bigg|_{\rm SR} &\simeq -\mu \sum_\lambda \frac{\d N_\lambda}{\d t}\bigg|_{\rm SR} \, ,
\qquad
\frac{\d J}{\d t}\bigg|_{\rm SR} = -\sum_\lambda m_\lambda\, \frac{\d N_\lambda}{\d t}\bigg|_{\rm SR} \, , \label{eq:dMdt_SR}
\end{align}
and hence
\begin{equation}
\frac{\d a_\star}{\d t}\bigg|_{\rm SR} = -\frac{1}{G M^2} \sum_\lambda
\left(m_\lambda - 2\alpha\, a_\star\right) \frac{\d N_\lambda}{\d t}\bigg|_{\rm SR} \, .
\label{eq:dadt_SR}
\end{equation}
The instability is seeded by vacuum fluctuations; numerically, we initialize each level with $N_\lambda(t_{\rm in})=N_0=1$. Since the rate changes as the black hole evolves, a level saturates once the integrated growth rate reaches $\int \d t\, \Gamma_\lambda^{\rm SR} \simeq \ln(N_{\rm sat}/N_0)$, with $N_{\rm sat} \simeq \Delta J_\lambda/m_\lambda$ fixed by the extracted angular momentum, so that the seed enters only logarithmically. We have verified that varying $N_0$ by several orders of magnitude leaves the final relic abundance unchanged. Along a trajectory, Hawking emission lowers $\alpha$, which can move a level into the superradiant regime, while the concurrent spin-down can move it out again.

The purely gravitational nature of the DM is essential for this production mechanism: non-gravitational decays, annihilations or self-interactions could deplete or reshape the dense cloud before the PBH evaporates. Their impact depends on the interaction and on the cloud density, and is not captured by the couplings that make thermal freeze-in efficient (e.g.\ for a Higgs portal~\cite{Chianese:2020yjo}); a rough estimate suggests that, for a broad range of parameters, preserving the cloud requires couplings well below those. We therefore neglect such interactions.
We also neglect two effects that deplete the cloud: GW emission, unavoidable for real fields~\cite{Brito:2014wla}, which is negligible only at small $\alpha$ and can substantially reduce the superradiant yield, especially for vectors~\cite{Jia:2025vqn}; and reabsorption, since the positive part of the rate in Eq.~\eqref{eq:dNdt_SR} freezes the cloud once the $m=2$ level or Hawking emission spins the PBH down below $a_{\star,c}(m=1)$, which neglects the reduction of the superradiant enhancement found in Ref.~\cite{Jia:2025vqn}. Our superradiant DM number densities should therefore be regarded as upper estimates; since depletion depends strongly on $\alpha$, it affects extended and monochromatic populations differently, so that this does not imply a bound on their ratio.

\section{Extended PBH populations in the early Universe}
\label{sec:population}

We now generalize the single-black-hole description of  Sec.~\ref{sec:kerrPBH} to a PBH population with an extended mass distribution, and embed it in an expanding Universe together with the SM bath and the DM production.

\subsection{PBH mass distributions}
\label{subsec:mass_distr}

Let $M_{\rm in}$ denote a PBH's mass at the common reference time $t_{\rm in}$ and $M$ its mass at a later time. The initial population is specified by the number-normalized density $f(M_{\rm in})$, which has units of inverse mass and is normalized to unity,
\begin{equation}
\frac{\d n_{\rm PBH}(t_{\rm in})}{\d M_{\rm in}}=n_{\rm PBH}(t_{\rm in})\,f(M_{\rm in})\, ,~~ \text{with}
~~ \int_0^\infty \d M_{\rm in}\,f(M_{\rm in})=1\, ,
\end{equation}
$n_{\rm PBH}(t_{\rm in})$ being the total PBH number density at $t_{\rm in}$.
The monochromatic, lognormal (LN), and power-law (PL) forms~\cite{Dolgov:1992pu,Green:2016xgy,Carr:1975qj,Cheek:2022mmy, Toghrai:2026qxh} are specified by
\begin{equation}
f(M_{\rm in})=
\begin{cases}
\delta_{\rm D}(M_{\rm in}-M_0), & \text{monochromatic},\\[2mm]
\frac{1}{\sqrt{2\pi}\,\sigma M_{\rm in}}
\exp\!\left[-\frac{\ln^2\!\big(M_{\rm in}/(M_{\rm peak}e^{\sigma^2})\big)}{2\sigma^2}\right], & \text{lognormal},\\[2mm]
\mathcal C M_{\rm in}^{-\nu}\, \Theta[M_{\rm in} - M_{\rm peak}]\Theta[10^{\sigma} M_{\rm peak} - M_{\rm in}] & \text{power law.}
\end{cases}
\label{eq:fPBH_distr}
\end{equation}
Here, $M_0$ denotes the PBH initial mass in the monochromatic case and $\sigma$ the width of the extended distributions, i.e.\ the standard deviation of $\ln M$ for the lognormal. Following the conventions of Refs.~\cite{Cheek:2022mmy,Gorton:2024cdm}, $M_{\rm peak}$ denotes in both extended cases the mass at which $f(M)$ peaks. For the lognormal, the number and energy per logarithmic mass interval, $\propto Mf(M)$ and $M^2f(M)$, peak at $M_{\rm peak}e^{\sigma^2}$ and $M_{\rm peak}e^{2\sigma^2}$, respectively. For the power law, $M_{\rm peak}$ is the lower edge and $\sigma$ the width in decades, $\nu$ the slope, $M_{\max}=10^\sigma M_{\rm peak}$, with normalization $\mathcal C=(\nu-1)/(M_{\rm peak}^{1-\nu}-M_{\max}^{1-\nu})$; we take $\nu=5/2$, the value expected for collapse during radiation domination~\cite{Carr:1975qj}. For the numerical integration, we truncate the lognormal to the mass range given in App.~\ref{app:GQ} and renormalize it on that range.

The distribution in Eq.~\eqref{eq:fPBH_distr} specifies the population at the reference time $t_{\rm in}$ (see Sec.~\ref{subsec:initial}). Since PBHs of different masses evaporate at different rates, the distribution evolves in time. Neglecting mergers and accretion, the number of PBHs per comoving volume is conserved along each trajectory $M_{\rm in}\to M(t)$ until the hole evaporates, so that~\cite{Mosbech:2022lfg,DeRomeri:2025dwm}
\begin{equation}
\frac{\d n_{\rm PBH}(t)}{\d M}
=
\left[\frac{a_{\rm sc}(t_{\rm in})}{a_{\rm sc}(t)}\right]^3
\frac{\d n_{\rm PBH}(t_{\rm in})}{\d M_{\rm in}}
\left|\frac{\partial M_{\rm in}}{\partial M}\right|_t\, ,
\label{eq:dndM_t}
\end{equation}
where $a_{\rm sc}$ is the scale factor. The factor $(a_{\rm sc}(t_{\rm in})/a_{\rm sc}(t))^3$ accounts for the dilution due to the expansion, while the Jacobian $|\partial M_{\rm in}/\partial M|_t$ accounts for the change in width of a mass interval as the PBHs lose mass. For a Schwarzschild black hole with constant $\varepsilon_M$, $M^3 = M_{\rm in}^3 - 3\varepsilon_M (t-t_{\rm in})/G^2$, so that $|\partial M_{\rm in}/\partial M|_t = M^2/M_{\rm in}^2$. For Kerr black holes, however, $\varepsilon_M$ depends on the spin, and superradiance provides an additional, strongly $\alpha$-dependent channel of mass and spin loss. The map $M_{\rm in}\to M(t)$ then has no closed form, and need not even be one-to-one, in which case the contributions of all initial masses reaching $M$ at time $t$ must be summed. We therefore evolve each mass bin numerically.

We use the Gauss--Legendre rule detailed in App.~\ref{app:GQ} to sample the distribution at $N_{\rm bin}$ masses $M_{k,{\rm in}}$ with initial number weights $p_k$, $\sum_k p_k=1$. Each bin is treated as a monochromatic sub-population with number density $n_{{\rm PBH},k}$, mass $M_k(t)$ and spin $a_{\star,k}(t)$. Once a bin reaches the end point of evaporation, set by a threshold mass $\sim (8\pi G)^{-1/2}$, we stop evolving it and keep it only as a numerical residual with negligible mass, so that the weights $p_k$ remain fixed and $n_{{\rm PBH},k}=p_k\,n_{\rm PBH}(t_{\rm in})\,a_{\rm sc}^{-3}$ at all times, with $n_{\rm PBH}(t_{\rm in})$ fixed in Sec.~\ref{subsec:initial}. Population quantities follow as
\begin{equation}
n_{\rm PBH}=\sum_{k}n_{{\rm PBH},k},\qquad
\rho_{\rm PBH}=\sum_{k}n_{{\rm PBH},k}M_k = n_{\rm PBH}\langle M\rangle,\qquad
\langle q\rangle=\sum_{k}p_k\, q_k\, ,
\end{equation}
for any per-PBH quantity $q_k$. In this way, $n_{\rm PBH}$ also counts evaporated bins, unlike the physical
distribution of surviving holes in Eq.~\eqref{eq:dndM_t}. The residual bins no longer emit and their contribution to
$\rho_{\rm PBH}$, a fraction $\sim(8\pi G)^{-1/2}/M_{k,{\rm in}}$ of their initial energy density, is negligible; they are a numerical device, and we do not consider stable Planck-mass relics.

Finally, we assume that all bins are initialized with the same spin $a_{\star,{\rm in}}$. PBHs formed during radiation domination are born almost non-rotating, $a_\star \sim
\mathcal{O}(10^{-3}$--$10^{-2})$~\cite{Chiba:2017rvs, DeLuca:2019buf, Mirbabayi:2019uph, Harada:2020pzb}, but larger spins can arise from formation during early matter domination or from collapsing Q-balls, oscillons or domain walls~\cite{Harada:2017fjm, Flores:2021tmc,Eroshenko:2021sez}. If binary capture is efficient, light PBHs can merge before evaporating~\cite{Hooper:2020evu}; repeated mergers drive the spin distribution towards a universal shape peaked at $a_\star \simeq 0.7$~\cite{Fishbach:2017dwv, Gerosa:2017kvu,Hofmann:2016yih,
Cheek:2022mmy}. Evolving a joint mass--spin distribution, as done for Hawking emission alone in Ref.~\cite{Cheek:2022mmy}, is left to future work: it would multiply the number of bins, and with it the cost of resolving the stiff superradiant growth in each.
We therefore consider two benchmarks: $a_{\star,{\rm in}} = 0.7$, motivated by mergers, and $a_{\star,{\rm in}} = 0.999$, a near-extremal case for comparison with Refs.~\cite{Bernal:2022oha, Jia:2025vqn}. 
For $m=1$, Eq.~\eqref{eq:astar_crit} restricts superradiance to $\alpha \lesssim 0.20$ ($0.48$) for
$a_{\star,{\rm in}} = 0.7$ ($0.999$) at $t_{\rm in}$; since evaporation lowers both $\alpha$ and $a_\star$, bins can enter or leave the superradiant regime as they evolve.

\subsection{Initial conditions and PBH domination}
\label{subsec:initial}

We consider a spatially flat Friedmann--Lema\^itre--Robertson--Walker background, with scale factor normalized to $a_{\rm sc}(t_{\rm in})=1$ and Hubble rate $H=\dot a_{\rm sc}/a_{\rm sc}$ fixed by the total energy density through $H^2 = 8\pi G \rho_{\rm tot}/3$. 
Following Ref.~\cite{Cheek:2022mmy}, we take the extended distribution of Eq.~\eqref{eq:fPBH_distr} as the initial condition at a time $t_{\rm in}$ during radiation domination, defined such that $M_{\rm peak}$ (or $M_0$ for a monochromatic population) equals a fraction $\gamma \simeq 0.2$ of the horizon mass, $M_{\rm peak} = \gamma\, \tfrac{4\pi}{3}\, \rho_{\rm rad}/H^3 = \gamma/(2GH)$. This fixes the plasma temperature at $t_{\rm in}$,
\begin{equation}
    T_{\rm in} = \left[\frac{45}{16\,\pi^3\, g_\star(T_{\rm in})\, G^3}\right]^{1/4} \sqrt{\frac{\gamma}{M_{\rm peak}}}\,,
    \label{eq:Tin}
\end{equation}
where $g_\star$ is the number of relativistic degrees of freedom of the SM bath, and we set $g_\star(T_{\rm in}) = 106.75$, appropriate for $T_{\rm in} \gg$~TeV in the mass range considered here. 

Treating the whole population as present at $t_{\rm in}$, rather than evolving each mass from its own formation time, is a good approximation for the lighter PBHs, which form earlier but evolve negligibly before $t_{\rm in}$, both
through Hawking emission and superradiant growth. Heavier PBHs, however, can only form once the horizon mass reaches their mass,  so that a necessary condition for consistency with formation by gravitational collapse is $M_{\rm max} \lesssim M_{\rm peak}/\gamma$. For our truncation, this requires $\sigma\lesssim0.37$ for the lognormal and $\sigma\lesssim0.70$ for the power law. For broader distributions, $f(M_{\rm in})$ should be regarded as a phenomenological initial condition, and a consistent treatment would require mass-dependent formation times, which is beyond the scope of this work. 

The initial PBH abundance $\beta$ is the ratio of PBH energy density to the energy density $\rho_{\rm rad}$ in the SM radiation bath. At the reference time,
\begin{equation}
\beta \equiv \frac{\rho_{\rm PBH}(t_{\rm in})}{\rho_{\rm rad}(t_{\rm in})}\, , \qquad
\rho_{\rm rad}(t_{\rm in}) = \frac{\pi^2}{30}\, g_\star(T_{\rm in})\, T_{\rm in}^4 \, ,
\end{equation}
which fixes the initial number density, $n_{\rm PBH}(t_{\rm in})=\beta\,\rho_{\rm rad}(t_{\rm in})/\langle M_{\rm in}\rangle$. For given $T_{\rm in}$ and $\beta$, all distributions therefore start with the same PBH energy density, distributed in mass as
\begin{equation}
\frac{1}{\rho_{\rm PBH}}\frac{\d \rho_{\rm PBH}}{\d\ln M_{\rm in}} = \frac{M_{\rm in}^2 f(M_{\rm in})}{\langle M_{\rm in}\rangle}\,,
\end{equation}
but with different number densities. Changing the width at fixed $M_{\rm peak}$ changes $\langle M_{\rm in}\rangle$, and hence the total number of PBHs and how many of them lie in the superradiant window.
For comparison with Ref.~\cite{Cheek:2022mmy}, we also introduce the rescaled abundance
\begin{equation}
\beta' \equiv \sqrt{\gamma}\left[\frac{g_\star(T_{\rm in})}{106.75}\right]^{-1/4} \beta \, .
\label{eq:beta_prime}
\end{equation}
Before appreciable evaporation, $\rho_{\rm PBH}\propto a_{\rm sc}^{-3}$ while $\rho_{\rm rad}\propto a_{\rm sc}^{-4}$, so that PBHs can come to dominate the energy density even if initially subdominant. During PBH domination the SM bath is sourced by evaporation, scaling approximately as $\rho_{\rm rad}\propto a_{\rm sc}^{-3/2}$~\cite{Bernal:2021yyb, Cheek:2022mmy}; we do not assume this scaling, but evolve the radiation
density explicitly. In the limit of strong domination, both the final entropy and the DM produced by evaporation scale with the PBH number density, so that the DM yield becomes approximately independent of $\beta$, while species produced earlier, such as by UV freeze-in, are diluted by the injected entropy.

For a monochromatic population with approximately constant $\varepsilon_M$, the lifetime is 
\begin{equation}
    \label{eq:lifetime}
    \tau(M_{\rm in})=\frac{G^2M_{\rm in}^3}{3\varepsilon_M}\, .
\end{equation} 
In a radiation-dominated background with $\tau\gg t_{\rm in}$, setting $H(T_{\rm ev})=1/(2\tau)$ gives the bath temperature at evaporation,
\begin{equation}
T_{\rm ev}(M_{\rm in})=\left[\frac{405\,\varepsilon_M^2}{16\pi^3g_\star(T_{\rm ev})}\right]^{1/4}
\frac{1}{G^{5/4}M_{\rm in}^{3/2}}\, .
\label{eq:Tev}
\end{equation}
PBHs dominate before evaporating for $\beta \gtrsim \beta_c^{\rm mono} \simeq T_{\rm ev}(M_0)/T_{\rm in}$, where we used $g_{\star s}\simeq g_\star$, valid for $T\gtrsim{\rm MeV}$. For an extended population, the long-lived heavy tail can dominate on its own, and we define the reference scale
\begin{equation}
\beta_{\rm ref}\equiv\frac{T_{\rm ev}(M_{\rm max})}{T_{\rm in}}
\simeq \left(\frac{M_{\rm peak}}{M_{\rm max}}\right)^{3/2}\beta_c^{\rm mono}
=
\begin{cases}
e^{-6\sigma-3\sigma^2/2}\,\beta_c^{\rm mono} & \text{lognormal,}\\
10^{-3\sigma/2}\,\beta_c^{\rm mono} & \text{power law,}
\end{cases}
\label{eq:crit_beta}
\end{equation}
with $M_0 = M_{\rm peak}$ in $\beta_c^{\rm mono}$ and $M_{\rm max}$ the upper truncation mass (see App.~\ref{app:GQ}).
Since only the tail lives as long as $M_{\rm max}$, and earlier evaporation injects radiation, both of which delay PBH-radiation equality, $\beta_{\rm ref}$ is a lower estimate of the critical abundance; we determine the onset of domination numerically.

\subsection{Evolution equations}
\label{subsec:coupledeqs}

Each mass bin $k$ evolves as a single PBH under Hawking emission and superradiance, following Eqs.~\eqref{eq:dMdt_HR}--\eqref{eq:dadt_HR} and \eqref{eq:dNdt_SR}--\eqref{eq:dadt_SR} with $M \to M_k$, $a_\star \to a_{\star,k}$, $\alpha \to \alpha_k \equiv G M_k \mu$, and occupation numbers $N_{k,\lambda}$ for each level $\lambda$,
\begin{align}
\frac{\d M_k}{\d t} &=
- \frac{\varepsilon_M(M_k,a_{\star,k})}{G^2 M_k^2}
- \mu \sum_\lambda \frac{\d N_{k,\lambda}}{\d t}\bigg|_{\rm SR} \, ,
\label{eq:dMdt_bin} \\[2mm]
\frac{\d a_{\star,k}}{\d t} &=
- a_{\star,k}\, \frac{\varepsilon_J(M_k,a_{\star,k}) - 2\, \varepsilon_M(M_k,a_{\star,k})}{G^2M_k^3}
\nonumber\\ &\quad - \sum_\lambda \frac{m_\lambda - 2\, \alpha_k\, a_{\star,k}}{G M_k^2}\,  \frac{\d N_{k,\lambda}}{\d t}\bigg|_{\rm SR}  \, ,
\label{eq:dadt_bin}
\end{align}
where $\d N_{k,\lambda}/\d t|_{\rm SR} = \Gamma^{\rm SR, +}_\lambda(M_k,a_{\star,k})\, N_{k,\lambda}$, as defined in Eq.~\eqref{eq:dNdt_SR}, with $\Gamma^{\rm SR}_\lambda$ set to zero when negative (see Sec.~\ref{subsec:superradiance}).
The evaporation functions $\varepsilon_M$ and $\varepsilon_J$ include all SM and DM degrees of freedom but not the emission of gravitons. Since gravitons carry a sizeable fraction of the angular momentum emitted by rapidly rotating black holes~\cite{Page:1976ki}, this underestimates the Hawking spin-down at large $a_\star$.

We neglect PBH mergers, so $\rho_{\rm PBH}(t)$ follows directly from the individual trajectories and is not evolved independently. The bin-level rates source the population-level equations,
\begin{align}
\frac{\d n_{\rm DM}}{\d t} + 3 H n_{\rm DM}
&= \sum_k n_{{\rm PBH},k}
\Bigg[
\Gamma_{{\rm HR}\to{\rm DM}}(M_k,a_{\star,k})
 + \sum_\lambda \frac{\d N_{k,\lambda}}{\d t}\bigg|_{\rm SR}
\Bigg] + R_{\rm UV}(T) \, ,
\label{eq:dndm_ext} \\[2mm]
\frac{\d \rho_{\rm rad}}{\d t} + 4 H \rho_{\rm rad}
&= \sum_k n_{{\rm PBH},k}\, \frac{\varepsilon_M^{\rm SM}(M_k,a_{\star,k})}{G^2 M_k^2} \, ,
\label{eq:drhorad_ext} \\[2mm]
H^2 &= \frac{8 \pi G}{3}\left(\rho_{\rm rad} + \rho_{\rm DM} + \rho_{\rm PBH} \right) .
\label{eq:friedmann_ext}
\end{align}
Here $\Gamma_{{\rm HR}\to{\rm DM}}=\int_{\mu}^{\infty}\d E\,\d^2N^{\rm DM}/(\d E\,\d t)$ is the total Hawking emission rate of DM per PBH, and $\varepsilon_M^{\rm SM}$the SM contribution to $\varepsilon_M$. The number density $n_{\rm DM}$ counts all DM particles, bound or free: superradiant quanta are added as the cloud grows, and if the cloud survives until the PBH evaporates, its release merely converts bound particles into free ones without changing $n_{\rm DM}$. In the Friedmann equation we approximate $\rho_{\rm DM}\simeq\mu\, n_{\rm DM}$, neglecting the kinetic energy of Hawking-emitted DM, and we neglect the energy removed from the bath by UV freeze-in. Both are expected to have a small effect on the expansion history, since DM carries at most a few percent of the energy emitted by the PBHs and is a negligible component of the total energy density before matter-radiation equality. The relic abundance, in turn, depends only on the conserved comoving number of DM particles.
Equation~\eqref{eq:drhorad_ext} assumes $p_{\rm rad}=\rho_{\rm rad}/3$, neglecting the deviation from it across thermal thresholds
[Eq.~(8a) of Ref.~\cite{Perez-Gonzalez:2020vnz}]. The temperature, and hence the entropy, are instead evolved including the variation of $g_{\star s}(T)$, as in Ref.~\cite{Perez-Gonzalez:2020vnz}, across these thresholds. Restoring the neglected term shifts the value of $\beta$ required for $\Omega_{\rm DM}h^2=0.12$ by at most $\sim10\%$ for the monochromatic population, comparable to the numerical precision of the contours near the onset of PBH domination.

The last term in Eq.~\eqref{eq:dndm_ext}, $R_{\rm UV}(T)$, is the rate of DM production per unit volume by gravitational UV freeze-in, i.e.\ SM annihilations through $s$-channel graviton exchange~\cite{Garny:2015sjg,Tang:2017hvq,Bernal:2018qlk},
\begin{equation}
R_{\rm UV}(T)=\delta_{\rm UV}(8\pi G)^2 T^8\, ,
\label{eq:UV_freezein}
\end{equation}
valid for $T \gg \mu$, with $\delta_{\rm UV} \simeq 1.9\times10^{-4}$ ($2.3\times10^{-3}$) for scalar (vector) DM~\cite{Bernal:2018qlk}.

Here, $T$ is the temperature of the SM bath, initialized at $T_{\rm in}$ and subsequently heated by evaporation. We set the reheating temperature to $T_{\rm rh}=T_{\rm in}$, which minimizes the UV freeze-in contribution for $\mu\ll T_{\rm in}$. In this regime, production is dominated by the highest temperatures and is computed within the evolution; in radiation domination, it gives~\cite{Bernal:2018qlk,Bernal:2020ili}
\begin{equation}
n_{\rm DM}^{\rm UV} (T_{\rm in})\simeq\frac{\delta_{\rm UV}}{\pi}\sqrt{\frac{10}{g_\star\left(T_{\rm in}\right)}}\,(8\pi G)^{3/2}\,T_{\rm in}^6\, ,
\label{eq:n_UV_light}
\end{equation}
before PBH dilution. We neglect the additional contribution from the reheating phase itself, which would increase this number density only by an $\mathcal O(1)$ factor~\cite{Bernal:2022oha}.
DM with $\mu\gg T_{\rm in}$ can instead only be produced during reheating, if the maximum temperature of the bath
exceeds $\mu$, so that the reheating phase cannot be neglected. Assuming a non-instantaneous reheating with $T_{\rm max}>\mu$, this production is completed before $t_{\rm in}$ and provides an initial number density~\cite{Bernal:2020ili}
\begin{equation}
n_{\rm DM}^{\rm UV} (T_{\rm in}) \simeq \frac{\delta_{\rm UV}}{\pi}\sqrt{\frac{10}{g_\star\left(T_{\rm in}\right)}}\,(8\pi G)^{3/2}\,\frac{T_{\rm in}^{10}}{\mu^4}\, ,
\label{eq:nDM_Tin}
\end{equation}
corresponding to a yield $Y_{\rm DM}^{\rm UV}=n_{\rm DM}^{\rm UV}/s(T_{\rm in})$, where $s(T)=(2\pi^2/45)\,g_{\star s}(T)\,T^3$ is the entropy density of the SM bath and $g_{\star s}$ its number of relativistic degrees of freedom in entropy, with the effective number density at $T_{\rm in}$~\cite{Bernal:2018qlk,Bernal:2020ili}.
In this case, we set $R_{\rm UV}=0$ in Eq.~\eqref{eq:dndm_ext}, since the bath is too cold to produce DM after $t_{\rm in}$, and add this contribution at the end of the evolution, diluted by the entropy factor $\mathcal D$ defined below.  Besides these contributions, we assume no other primordial DM population, i.e.\ we neglect DM produced gravitationally during or at the end of inflation~\cite{Chung:1998zb, Kolb:2023ydq}, which depends on the inflationary model.

The final yield $Y_{\rm DM}=n_{\rm DM}/s$ depends on the entropy dilution factor
\begin{equation}
\mathcal D\equiv\frac{a_{\rm sc}^3(t_{\rm end})\,s(T_{\rm end})}{a_{\rm sc}^3(t_{\rm in})\,s(T_{\rm in})}\, ,
\end{equation}
the ratio of final to initial comoving SM entropy, where $t_{\rm end}$ is the time at which the last PBH bin evaporates and DM production and entropy injection end. Since the comoving number of PBHs in each initial mass interval is fixed until evaporation, the PBH-sourced yield per logarithmic interval of initial mass is
\begin{equation}
\frac{\d Y_{\rm DM}^{\rm PBH}}{\d\ln M_{\rm in}}
=\frac{\beta\,\rho_{\rm rad}(t_{\rm in})}{\mathcal{D}\,s(T_{\rm in})\,\langle M_{\rm in}\rangle}\,
M_{\rm in}f(M_{\rm in})\,N_{\rm DM}(M_{\rm in})\, ,
\label{eq:mass_resolved_yield}
\end{equation}
where
\begin{equation}
N_{\rm DM}(M_{\rm in}) = N_{\rm DM}^{\rm HR}(M_{\rm in}) + N_{\rm DM}^{\rm SR}(M_{\rm in}) = \int_{t_{\rm in}}^{t_{\rm ev}}\d t\;\Gamma_{{\rm HR}\to{\rm DM}}\big(M(t),a_\star(t)\big) + \sum_\lambda\big[N_\lambda(t_{\rm ev})-N_0\big]
\label{eq:NDM_perPBH}
\end{equation}
is the total number of DM quanta generated by one PBH of initial mass $M_{\rm in}$ through Hawking emission over its lifetime and the growth of its superradiant clouds, i.e.\ from $t_{\rm in}$ to $t_{\rm ev}$.
In the monochromatic limit, $Y_{\rm DM}^{\rm PBH}=\beta\rho_{\rm rad}(t_{\rm in})\,N_{\rm DM}(M_0)/[\mathcal D\,s(T_{\rm in})\,M_0]$.
Since $\mathcal D$ is common to all mass intervals, the DM produced by the lighter PBHs, which evaporate earlier, can be diluted by the evaporation of the longer-lived heavier ones. This has no counterpart in the monochromatic case, where the PBHs that produce the DM and those that dilute it coincide. The freeze-in contribution is diluted by the entropy injected after its production, which differs between populations, so that a common $T_{\rm in}$ does not imply identical final freeze-in yields.

After $t_{\rm end}$, the comoving DM number and SM entropy are both conserved, so the total yield $Y_{\rm DM}=Y_{\rm DM}^{\rm PBH}+Y_{\rm DM}^{\rm UV}$ is frozen and the present abundance of nonrelativistic DM is
\begin{equation}
\Omega_{\rm DM}h^2=\frac{\mu\,Y_{\rm DM}\,s_0}{\rho_{c,0}/h^2}\, ,
\label{eq:omega_dm}
\end{equation}
where $h$ is the dimensionless Hubble parameter, $s_0\simeq2.89\times10^3\,{\rm cm^{-3}}$ is the present entropy density and $\rho_{c,0}/h^2\simeq1.05\times10^{-5}\,{\rm GeV\,cm^{-3}}$ the critical density. We use the tables of $g_\star(T)$ and $g_{\star s}(T)$ from Ref.~\cite{Saikawa:2020swg}.

The system of equations~\eqref{eq:dMdt_bin}--\eqref{eq:friedmann_ext} is solved with a modified version of the extended-distribution framework of \texttt{FRISBHEE}~\cite{Cheek:2022mmy}. Since superradiance adds a second, strongly $\alpha$-dependent mass- and spin-loss channel, the semi-analytic Jacobian method of Ref.~\cite{Cheek:2022mmy} cannot be applied directly. Instead, we co-integrate the trajectories of all quadrature nodes within the common cosmological background, as detailed in App.~\ref{app:GQ}.

\section{Results}
\label{sec:results}
In this section we present our results. We first compare the DM produced by extended PBH populations with that of a monochromatic population with the same initial abundance $\beta$ and $M_0=M_{\rm peak}$, and then determine the initial abundance required to reproduce the observed relic density, together with the relevant constraints.

\subsection{DM production: extended versus monochromatic distributions}
\label{sub:DMprod}

\begin{figure}[!htb]
    \centering
    \includegraphics[width=0.9\linewidth]{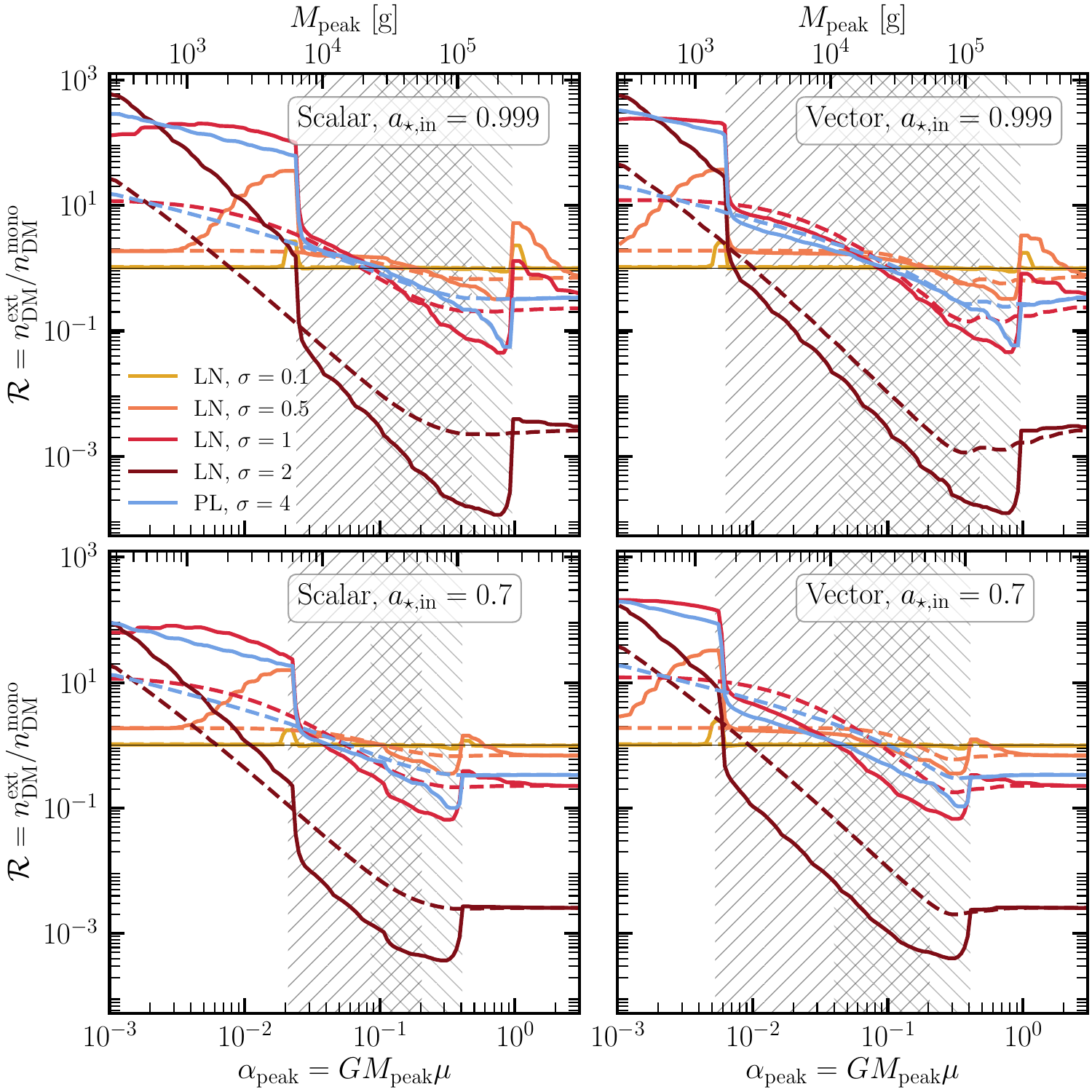}
\caption{Ratio $\mathcal R$ between the DM number density today produced by an extended PBH population and that of a monochromatic population as a function of $\alpha_{\rm peak}=GM_{\rm peak}\,\mu$ (bottom axis) and of $M_{\rm peak}$ for $\mu = 10^9$ GeV (top axis), for scalar ({\bf left}) and vector ({\bf right}) DM and for $a_{\star,\rm in} = 0.999$
({\bf top}) and $0.7$ ({\bf bottom}). Colors correspond to lognormal distributions with $\sigma = 0.1$ ({\bf\textcolor{cLNo}{yellow}}), $0.5$ ({\bf\textcolor{cLNa}{orange}}), $1$ ({\bf\textcolor{cLNb}{red}})
and $2$ ({\bf\textcolor{cLNc}{dark red}}), and to a power law with $\nu = 5/2$ and $\sigma = 4$ ({\bf\textcolor{cPL}{light blue}}). Note that $\sigma$ refers to a natural-log width for the lognormal, but a width in decades for the power law. Dashed (solid) lines refer to DM produced through Hawking emission only (Hawking emission plus superradiance). The hatched bands show the superradiant windows of the $m = 1$ (\,//\,) and $m = 2$ (\,$\backslash \backslash$\,) levels.}
    \label{fig:NDM_ratios_mDM9}
\end{figure}

For $\beta\ll\beta_{\rm ref}$, the PBHs never dominate and the DM yield is linear in $\beta$, so that the ratio between the number of DM particles produced by an extended and by a monochromatic population with the same $\beta$ and $M_0=M_{\rm peak}$ is independent of $\beta$. Writing $n_{\rm DM}=n_{\rm PBH}\langle N_{\rm DM}\rangle$, with $N_{\rm DM}$ the number of DM
particles produced per PBH, Eq.~\eqref{eq:NDM_perPBH}, and using $n_{\rm PBH}^{\rm ext}/n_{\rm PBH}^{\rm mono}=M_{\rm peak}/\langle M_{\rm in}\rangle$ at equal initial energy density, it reads
\begin{equation}
\mathcal R \equiv \frac{n_{\rm DM}^{\rm ext}}{n_{\rm DM}^{\rm mono}} = \frac{M_{\rm peak}}{\langle M_{\rm in}\rangle}\;\frac{\langle N_{\rm DM}\rangle}{N_{\rm DM}(M_{\rm peak})}\, .
\label{eq:R_def}
\end{equation}
The first factor accounts for the smaller number of PBHs in the extended population, $M_{\rm peak}/\langle M_{\rm in}\rangle\simeq e^{-3\sigma^2/2}$ for the lognormal, up to truncation effects (see Eq.~\eqref{eq:LN_moments}), and $\simeq1/3$ for the power law; the second for the different number of DM particles produced per PBH. Figure~\ref{fig:NDM_ratios_mDM9} shows $\mathcal R$ for $\mu=10^9\,$GeV, for Hawking-emission only (dashed lines) and with superradiance included (solid lines). The comparison between solid and dashed curves thus measures the superradiant enhancement of the extended population relative to that of the monochromatic one: a solid curve below its dashed counterpart does not imply that superradiance reduces the DM production of the extended population, but only that it enhances it less, since a smaller part of its production comes from PBHs inside the superradiant windows. We exclude gravitational UV freeze-in from $\mathcal R$, since it depends only on $T_{\rm in}$, common to both populations, and would hence mask the differences due to the PBH mass distribution.

\textit{Hawking emission only.}
The behavior of $\mathcal R$ when only Hawking emission is included is controlled by the transition between two regimes of DM emission.  Throughout, we call a PBH hot (cold) if $M_{\rm in}<M_T$ ($M_{\rm in}>M_T$), with $M_T\equiv(8\pi G\mu)^{-1}\simeq1.1\times10^{4}\,{\rm g}\,(10^9\,{\rm GeV}/\mu)$ the mass at which a Schwarzschild PBH has $T_{\rm PBH}=\mu$. For rotating PBHs this is a reference scale rather than a sharp threshold, since their temperature is lower but co-rotating modes with $E\lesssim m\Omega_H$ are emitted efficiently. Hot PBHs emit DM throughout their lifetime, with $N_{\rm DM}\propto M_{\rm in}^2$, whereas cold ones emit DM only at the end of their evaporation, with $N_{\rm DM}$ approximately independent of $M_{\rm in}$~\cite{Cheek:2021odj}.

If the whole distribution is hot, $M_{\max}\ll (8\pi G\mu)^{-1}$, then $\langle N_{\rm DM}\rangle / N_{\rm DM}(M_{\rm peak}) \simeq \langle M_{\rm in}^2 \rangle / M_{\rm peak}^2$, and $\mathcal R\simeq e^{5\sigma^2/2}$ for the lognormal and $\simeq10^{\sigma/2}$ for the power law: the extended population produces more DM. If it is cold, $M_{\min}\gg (8\pi G\mu)^{-1}$, every PBH produces the same amount of DM and $\mathcal R\simeq M_{\rm peak}/\langle M_{\rm in}\rangle<1$, reflecting the smaller number of PBHs. In between, $\mathcal R$ decreases as $\alpha_{\rm peak}^{-2}$ for a broad lognormal, most of whose PBHs are already cold while the monochromatic yield still grows as $M_{\rm peak}^2$, and more slowly, as $\alpha_{\rm peak}^{-1/2}$, for the power law, whose PBHs lie mostly close to the peak. This transition spans a range comparable to the width of the distribution, so that the hot plateaus of the power law and of the lognormal with $\sigma=2$ lie outside Fig.~\ref{fig:NDM_ratios_mDM9}.

\textit{Including superradiance.}
A level $\lambda$ saturates only if $\alpha$ lies inside its superradiant window: below the upper edge, $\alpha_{\max}=m\,a_\star/[2(1+\sqrt{1-a_\star^2})]$ (Eq.~\eqref{eq:astar_crit}), and above the lower edge, where the growth becomes too slow to saturate the cloud within the PBH lifetime, $\Gamma^{\rm SR}_\lambda\tau\lesssim\ln(N_{\rm sat}/N_0)$.
Far below the threshold, the rates of Eqs.~\eqref{eq:G211}--\eqref{eq:G2122} take the form $\Gamma^{\rm SR}_\lambda\simeq m\mathcal A_\lambda\,a_\star\,\alpha^{p}\mu$, with $p=8,\,12,\,6,\,10$ for the $|211\rangle$, $|322\rangle$, $|1011\rangle$ and $|2122\rangle$ levels, and $\mathcal A_\lambda$ the corresponding numerical prefactors. Given the lifetime of Eq.~\eqref{eq:lifetime}, the whole distribution lies inside the window of level $\lambda$ if
\begin{equation}
    M_{\min} \gtrsim \left[\frac{3\varepsilon_M\ln(N_{\rm sat}/N_0)}{m \mathcal A_\lambda\,a_\star}\right]^{\frac{1}{p+3}}
    G^{-\frac{p+2}{p+3}}\, \mu^{-\frac{p+1}{p+3}}
    \qquad \text{and} \qquad
    M_{\max} \lesssim \frac{\alpha_{\max}(m)}{G\mu}\,.
    \label{eq:SR_window}
\end{equation}
Equation~\eqref{eq:SR_window} only defines a reference window: whether a bin actually saturates depends on its evolution, through Hawking spin-down, entry into or exit from the instability, and competition between levels. A saturated level holds $N_{{\rm sat},\lambda}\simeq GM_{\rm in}^2\,\Delta a_{\star,\lambda}/m_\lambda$ particles, so that superradiant production scales as $M_{\rm in}^2$, as in the hot Hawking regime but with a much larger coefficient; when both levels saturate, $\sum_\lambda N_{{\rm sat},\lambda}\simeq GM_{\rm in}^2(a_{\star,{\rm in}}-3\alpha)$ at first order in $\alpha$. 

Since saturated levels yield $N_{\rm DM}\propto M_{\rm in}^2$, the contribution of a logarithmic mass interval scales as $M_{\rm in}^3f(M_{\rm in})$, so that even a sparsely populated heavy tail can dominate the superradiant production. For increasing $\alpha_{\rm peak}$, the ratio in Fig.~\ref{fig:NDM_ratios_mDM9} thus depends on which part of the extended distribution lies inside each window compared with the monochromatic population. Below the lower edge of the $m=1$ window, only the heavier PBHs of the extended population saturate, and $\mathcal R$ is strongly enhanced with respect to the Hawking-only case. The enhancement grows with the width of the distribution, from a small bump for $\sigma=0.1$ to more than one decade in $\alpha_{\rm peak}$ for $\sigma=1$. Once the peak enters the $m=1$ window, the monochromatic population saturates as well; since $N_{\rm sat}\propto M_{\rm in}^2$, the superradiant factor largely cancels and $\mathcal R$ drops back close to its Hawking-only value. Further inside, $\mathcal R$ falls below it, as the heavier PBHs, which dominate production in broad distributions, leave the windows while the monochromatic population still saturates. For $\sigma=2$, only the lighter tail of the distribution lies inside the windows, while most PBHs are heavier and produce DM only through Hawking emission: once the monochromatic population saturates, $\mathcal R$ thus falls immediately well below its Hawking-only value. Finally, at the upper edge of the $m=2$ window, $\alpha_{\rm peak}\simeq1$, the monochromatic population loses superradiant production altogether and $\mathcal R$ jumps up; for the lognormal, the lighter PBHs still inside the windows make it overshoot its cold limit, $M_{\rm peak}/\langle M_{\rm in}\rangle$, before relaxing to it, while for the power law, which has no PBHs lighter than $M_{\rm peak}$, it rises directly to it. Cloud depletion, which we neglect,  could change $\mathcal R$ in either direction.

Two further comments are in order. First, at fixed $a_{\star,\rm in}$ the windows are wider for vector than for scalar DM. Their upper edges, $\alpha_{\max}$, depend only on the PBH spin and on $m$, and are the same for both, whereas their lower edges are set by the growth rate. Since vector levels grow faster, Eq.~\eqref{eq:vector_scalar_rate_ratio}, they saturate at smaller masses, e.g.\ the $m=1$ window starts at $M_{\rm peak}\simeq1.8\times10^{3}$ g instead of $\simeq6\times10^{3}$ g for $\mu=10^9$ GeV and $a_{\star,\rm in} = 0.999$.
Second, a lower initial spin hardly affects the Hawking emission only ratio, since all PBHs share the same initial spin, but it narrows the windows, whose upper edges decrease from $\alpha_{\max}\simeq0.48$ ($0.96$) to $\simeq0.20$ ($0.41$) for $m=1$ ($m=2$) at $a_{\star,{\rm in}}=0.7$, and reduces the extracted angular momentum, $\Delta J\propto a_{\star,{\rm in}}-a_{\star,c}$.
All superradiant features are therefore weaker: the enhancement below the window is reduced by a factor of a few (about ten for the lognormal with $\sigma=2$), and the dip and the jump at the upper edge are smaller.
Overall, at the same $M_{\rm peak}$ and $\beta$, the mass spread changes the DM yield by up to several orders of magnitude in either direction with respect to the monochromatic approximation, with the largest effects near the edges of the superradiant windows.

\subsection{Relic abundance}

\begin{figure}[!htb]
    \centering
    \includegraphics[width=\linewidth]{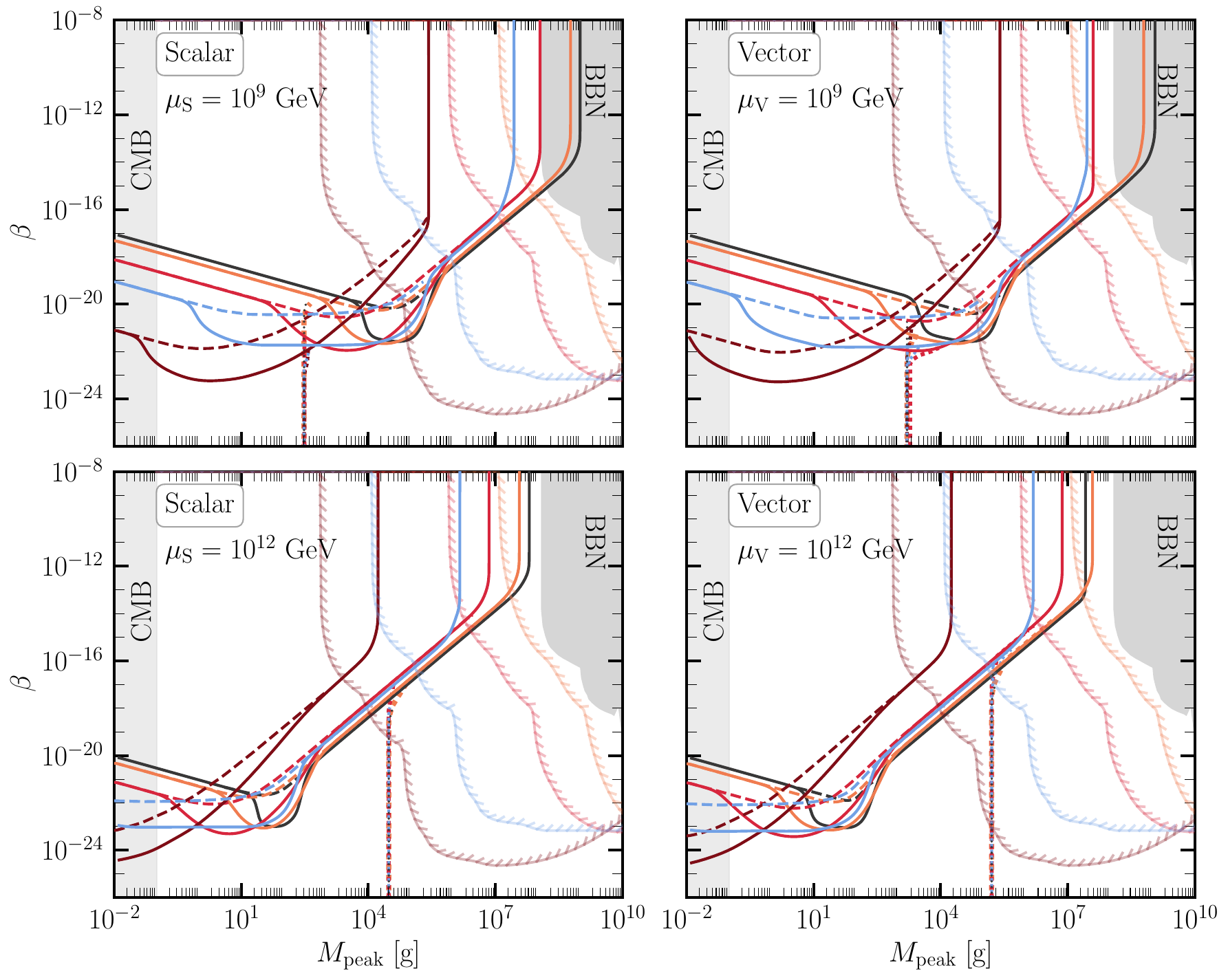}
    \caption{Contours of $\Omega_{\rm DM}h^2 = 0.12$ in the $(M_{\rm peak},\beta)$ plane for $\mu = 10^9\,$GeV (\textbf{top}) and $\mu = 10^{12}\,$GeV (\textbf{bottom}), with $a_{\star,{\rm in}} = 0.999$, for scalar ({\bf left}) and vector ({\bf right}) DM. Colors correspond to the monochromatic population ({\bf\textcolor{cMono}{black}}), to a power law with $\nu = 5/2$ and $\sigma = 4$ ({\bf\textcolor{cPL}{light blue}}), and to lognormal distributions with $\sigma = 0.5$ ({\bf\textcolor{cLNa}{orange}}), $1$ ({\bf\textcolor{cLNb}{red}}) and $2$ ({\bf\textcolor{cLNc}{dark red}}). Line styles indicate the production channels included: Hawking emission only (dashed), Hawking emission and superradiance (solid), and Hawking emission, superradiance and UV freeze-in (dotted). Shaded regions and hatched lines indicate regions in conflict with CMB or BBN observations; see the text for details. }
    \label{fig:beta_1}
\end{figure}

Figure~\ref{fig:beta_1} shows the initial abundance $\beta$ required to reproduce $\Omega_{\rm DM}h^2=0.12$~\cite{ParticleDataGroup:2026mpi} for $\mu = 10^9\,$GeV and $10^{12}\,$GeV. For $\beta<\beta_{\rm ref}$, the abundance is linear in $\beta$,
\begin{equation}
\Omega_{\rm DM}\propto\mu\,\beta\,\frac{T_{\rm in}}{\langle M_{\rm in}\rangle}\,\langle N_{\rm DM}\rangle\propto\mu\,\beta\,M_{\rm peak}^{-3/2}\,\frac{M_{\rm peak}}{\langle M_{\rm in}\rangle}\,\langle N_{\rm DM}\rangle\, ,
\label{eq:Omega_HR}
\end{equation}
where we used $T_{\rm in}\propto M_{\rm peak}^{-1/2}$, so that an extended population requires $\beta{\rm ext}=\beta{\rm mono}/\mathcal R$, with $\mathcal R$ the ratio of Sec.~\ref{sub:DMprod}. For a monochromatic population with Hawking emission only (dashed lines), this gives $\beta\propto\mu^{-1}M_{\rm peak}^{-1/2}$ for hot PBHs and $\beta\propto\mu\,M_{\rm peak}^{3/2}$ for cold ones, in agreement with previous results~\cite{Bernal:2022oha, Cheek:2021cfe, Jia:2025vqn}. For a monochromatic population, our results reproduce those of Ref.~\cite{Bernal:2022oha}, while those of Ref.~\cite{Jia:2025vqn} lie above ours, as they include GW depletion and reabsorption of the clouds. Extended populations follow the same trends, but with $\mathcal R>1$ for hot distributions, which therefore require a lower $\beta$, and $\mathcal R<1$ for cold ones, which require a higher one, as also found in  Ref.~\cite{Cheek:2022mmy}. Once the PBHs dominate before evaporating, the yield becomes independent of $\beta$ (Sec.~\ref{subsec:initial}), and the contours turn vertical. The dotted lines also include UV freeze-in, which depends only on $T_{\rm in}$, and hence on $M_{\rm peak}$, and grows towards lighter PBHs. As freeze-in alone approaches the observed abundance, the PBH contribution needed, and hence the required $\beta$, drops steeply: the dotted contours bend downward and end at the value of $M_{\rm peak}$ below which
freeze-in alone overproduces DM. As long as the PBHs do not dominate, this value does not depend on $\beta$ or on
the shape of the distribution.

Superradiance appears in Fig.~\ref{fig:beta_1} as a pronounced dip of the contours. For $a_{\star,{\rm in}}=0.999$, the windows of the $m=1$ and $m=2$ superradiant levels together span $0.02\lesssim\alpha\lesssim1$ for scalar and $0.006\lesssim\alpha\lesssim1$ for vector DM, across the transition between hot and cold PBHs, so that the dip sits at the turnover of the Hawking-only contours and pushes them below their minimum. 
Since the upper edges of the windows are fixed in $\alpha$, while the lower edges depend only weakly on $\mu$, the dip moves to lighter PBHs for heavier DM:  for the monochromatic population, it spans $6\times10^{3}\,(2\times10^3)\lesssim M_{\rm peak}\lesssim2.6\times10^{5}\,$g for scalar (vector) DM with $\mu=10^9\,$GeV, and $ 20\,(8)\lesssim M_{\rm peak}\lesssim260\,$g for $\mu=10^{12}\,$GeV. The windows are wider for vector DM since, as discussed in Sec.~\ref{sub:DMprod}, superradiance is faster and saturation is reached at smaller PBH masses.

For extended populations, the dip starts as soon as the heaviest PBHs enter the window, i.e.\ at an $M_{\rm peak}$ smaller by $M_{\max}/M_{\rm peak}$: about one decade for the lognormal with $\sigma=0.5$, five for $\sigma=2$, and four for the power law. Its upper edge, set by $\alpha_{\max}$ of the $m=2$ level, is instead essentially independent of the distribution, so that wider distributions produce broader but, as discussed in Sec.~\ref{sub:DMprod}, generally shallower dips. We recall that these superradiant enhancements are upper estimates, since reabsorption and GW emission of the cloud are neglected (Sec.~\ref{subsec:superradiance}). As already visible in Refs.~\cite{Bernal:2022oha, Jia:2025vqn}, since the freeze-in limit scales as $\mu^{2/3}$, whereas the superradiant window moves to lighter PBHs roughly as $\mu^{-1}$, the superradiant feature lies outside the freeze-in region only for $\mu\lesssim10^{10}$--$10^{11}\,$GeV, as for $\mu=10^9\,$GeV in Fig.~\ref{fig:beta_1}. For heavier DM, as for $\mu=10^{12}\,$GeV, the superradiant enhancement can then only be realized if the PBHs dominate before evaporating, since the entropy injected by their evaporation dilutes the earlier freeze-in population while the PBH-produced yield becomes independent of $\beta$, or for formation temperatures lower than in our benchmark, e.g.\ for a smaller collapse efficiency $\gamma$.

The shaded regions in Fig.~\ref{fig:beta_1} correspond to independent constraints, which we adapt to extended populations as follows.

\textit{Cosmic Microwave Background (CMB).} The upper bound on the tensor-to-scalar ratio limits the Hubble rate at the end of inflation, $H_I \lesssim 6\times10^{13}\,$GeV~\cite{Planck:2018jri}. Since PBHs form after inflation, $H(t_{\rm in}) \leq H_I$, which bounds the formation temperature from above and, through Eq.~\eqref{eq:Tin}, the mass that sets it from below, $M_{\rm peak} \gtrsim 0.1\,$g~\cite{Bernal:2022oha}. This bound, shown as a light-gray shaded region on the left side of Fig.~\ref{fig:beta_1}, constrains the formation epoch rather than the PBH abundance, and therefore applies to $M_{\rm peak}$ irrespective of the width of the distribution. 

\textit{BBN.} PBHs evaporating after $T \sim$\,MeV inject energetic particles that alter the light-element abundances, which constrains the initial abundance of PBHs with $M \gtrsim 10^9\,$g. For a monochromatic population we use the bound $\beta_{\rm max}^{\rm BBN}(M)$ of Ref.~\cite{Carr:2020gox} for non-rotating PBHs. Since this constraint is linear in the abundance, we recast it for extended populations as follows~\cite{Carr:2017jsz, Carr:2026hot}
\begin{equation}
 \sum_k \frac{\beta_k^{\rm eff}}{\beta_{\rm max}^{\rm BBN}(M_{k,{\rm in}})}\lesssim1\, ,
 \qquad
 \beta_k^{\rm eff}=\beta\frac{p_kM_{k,{\rm in}}}{\sum_l p_lM_{l,{\rm in}}}
 \left(\frac{M_{k,{\rm in}}}{M_{\rm peak}}\right)^{1/2},
 \label{eq:BBN_extended}
\end{equation}
where the first factor is the initial energy fraction in bin $k$, and the second accounts for the common formation temperature $T_{\rm in}(M_{\rm peak})$ of all bins, whereas the monochromatic bounds, which we convert from $\beta'$ through Eq.~\eqref{eq:beta_prime}, assume that each mass forms at its own horizon crossing during radiation domination. This
recast assumes that the contributions of different bins add up linearly. Since different light-element observables dominate the monochromatic bound at different masses, applying the combined bound to the whole distribution can overestimate the constraint; a more precise treatment would recast each observable separately~\cite{Carr:2017jsz}. The BBN bound for monochromatic distribution is shown as the gray shaded region on the right-side of Fig.~\ref{fig:beta_1}. We evaluate Eq.~\eqref{eq:BBN_extended} for the same truncated distributions used in the evolution. Since the heavy tail evaporates last, the BBN bound becomes stronger for broader distributions and reaches smaller $M_{\rm peak}$; the recast bounds are shown as hatched lines in the color of each distribution. For each distribution, a contour is viable only where it satisfies its own recast BBN bound: a broad heavy tail extends superradiant production to smaller $M_{\rm peak}$, but also tightens the BBN constraint.

\textit{GWs.} Finally, if PBHs dominate the energy density, their Poisson density fluctuations induce a stochastic GW background, strongly enhanced by the sudden end of the PBH-dominated era in the monochromatic case. Requiring that it does not exceed the BBN bound on dark radiation gives
$\beta\lesssim1.1\times10^{-6}(M_0/10^4\,{\rm g})^{-17/24}$~\cite{Domenech:2020ssp}. For extended populations, the gradual evaporation strongly suppresses the induced signal and substantially relaxes the bound~\cite{Papanikolaou:2022chm, He:2026neq}. In any case, the bound only applies at large $\beta$, where the relic abundance no longer depends on $\beta$, and lies above the range shown in Fig.~\ref{fig:beta_1}; we mention it for completeness.

\section{Conclusions}
\label{sec:conclusion}

Light PBHs that evaporate before BBN are a natural source of purely gravitationally interacting DM. Besides Hawking emission, rotating PBHs can produce bosonic DM through superradiance, which converts part of their spin into bound clouds released at evaporation. In this work, we have studied the interplay between these two channels for scalar and vector DM beyond the monochromatic approximation adopted in previous studies~\cite{Bernal:2022oha, Jia:2025vqn}. Our analysis relies on a framework in which the masses, spins and superradiant clouds of lognormal and power-law PBH populations are evolved consistently within a common cosmological background, together with the SM bath and gravitational UV freeze-in, using Kerr graybody factors that account for the DM mass.

Our main findings can be summarized as follows. At the same initial energy density and peak mass, the monochromatic approximation can over- or underestimate the DM yield of an extended population by several orders of magnitude. Broad distributions contain fewer but heavier PBHs, so that the yield is set by the production-weighted mass distribution, and the PBHs that dominate production need not be those that dominate the number. With Hawking emission only, broad distributions produce more DM if the PBHs can emit DM from the start of their evaporation, and less if they can only do so at its end, since every PBH then emits the same amount. Superradiance amplifies these differences near the edges of the superradiant windows. The DM yield is strongly enhanced when only the heavy tail of the distribution saturates its clouds, and strongly suppressed when the monochromatic population does while most of the distribution lies outside the windows, down to $\sim10^{-4}$ times the monochromatic yield for a lognormal with $\sigma=2$; this suppression is relative to the monochromatic prediction, and does not mean that superradiance reduces the production of the extended population. In the $(M_{\rm peak},\beta)$ plane, superradiance produces a pronounced dip of the $\Omega_{\rm DM}h^2=0.12$ contours at the transition between the hot- and cold-PBH branches. For extended populations, the dip starts at lighter peak masses, once their heaviest PBHs, carrying sufficient production weight, enter the superradiant windows, while it ends at roughly the same mass as for a monochromatic population, set by the PBH spin. Wider distributions therefore produce broader dips, but shallower ones, since at any peak mass only part of the population saturates its clouds. Vector DM, whose superradiant growth is much faster, saturates at lighter PBHs, which widens the superradiant windows, while a lower initial spin narrows them and weakens all superradiant features. We also recast the BBN bound for each distribution, and find that it becomes considerably stronger for broad populations, whose long-lived heavy tail evaporates last: the same tail that extends superradiant production to smaller peak masses also tightens the constraint, so that a wider production window does not necessarily imply a larger viable parameter space. Finally, gravitational UV freeze-in, set by the formation temperature, excludes the lightest PBHs independently of the distribution, as long as the PBHs do not dominate the energy density.

Our superradiant yields should be regarded as upper estimates for each population, since we neglect the reabsorption of the clouds and their depletion through GW emission, which can reduce the vector yield by more than an order of magnitude~\cite{Jia:2025vqn}; as these effects depend on the PBH mass, they can change the ratio between extended and monochromatic populations in either direction. Moreover, we have used leading-order analytic superradiant rates, a common initial spin for all PBHs, and a common initial time. Natural extensions of this work include cloud-loss processes, polarization-resolved Proca graybody factors~\cite{Calza:2026dpr}, joint mass and spin distributions with mass-dependent formation times, and the computation of the induced GW background for extended populations. 

More generally, our results show that gravitational DM production from rotating PBHs cannot be reliably predicted without a consistent treatment of their mass distribution, especially in the presence of superradiance.

\section*{Acknowledgments}
We are grateful to Yuber F.~Perez-Gonzalez for assistance with the graybody factors of Kerr black holes and for in-depth help with \texttt{FRISBHEE} and its latest, unreleased version. We also thank Marco Calzá for the useful discussions on Kerr graybody factors calculations, Lucien Heurtier for assistance with \texttt{FRISBHEE} and related papers, Giorgio Arcadi for useful discussions on entropy dilution, and Marco Manno for feedback on the manuscript.

A.G. acknowledges support
from the Royal Society, UK, funding reference: NIF\ R1\ 253963. V.D.R.~and A.T.~acknowledge financial support from  CIDEXG/2022/20 (Generalitat Valenciana), the Spanish grants PID2023-147306NB-I00 and CEX2023-001292-S (MCIU/AEI/10.13039/ 501100011033). V.D.R.~and A.T.~also gratefully acknowledge the computer resources at GLUON and the technical support provided by the Instituto de Física Corpuscular, IFIC (CSIC-UV). GLUON was funded by the Ministry of Science, Innovation and Universities of Spain, reference: EQC2019-006074-P (Update of the IFIC Computing Center). Anthropic's Claude AI was used to assist with code development, figure preparation, and language editing. All scientific ideas, methodological decisions and interpretations are the authors' own.

\appendix

\section{Gaussian quadrature for PBH mass distributions}
\label{app:GQ}

Gauss--Legendre quadrature approximates a definite integral by integrating exactly the Hermite interpolating polynomial of degree $2N-1$ that matches both the integrand and its derivative at $N$ nodes $z_k$, $k=1,\dots,N$. Choosing the nodes as the roots of the degree-$N$ Legendre polynomial $\mathcal{P}_N(x)$, i.e.\ the orthogonal polynomial family associated with the uniform weight on $[-1,1]$, the derivative terms drop out and the rule becomes exact for any polynomial of degree up to $2N-1$~\cite{GQ_Golub, StoerBulirsch2002},
\begin{equation}
    \int_{-1}^{1} g(x)\, \d x = \sum_{k=1}^N w_k^{\rm GL}\, g(z_k)
    + \frac{g^{(2N)}(\eta)}{(2N)!} \int_{-1}^{1} \frac{[\mathcal{P}_N(x)]^2}{k_N^2}\, \d x \, ,
\end{equation}
for some $\eta\in(-1,1)$, where $w_k^{\rm GL}$ are the Gauss--Legendre weights and $k_N$ is the leading coefficient of $\mathcal{P}_N$. The error term is controlled by the $2N$-th derivative of the integrand, so the rule converges fastest for smooth integrands.

We apply the rule in the variable $u \equiv \log_{10}M$. We truncate the lognormal at $\pm 4\sigma$ around the center of the distribution in $\ln M$, $M_{\rm peak}\, e^{\sigma^2}$, and take the power law on its full mass range,
\begin{equation}
    M_{\rm min} =
    \begin{cases}
        M_{\rm peak}\, e^{\sigma^2 - 4\sigma} & \text{lognormal,} \\
        M_{\rm peak} & \text{power law,}
    \end{cases}
    \qquad
    M_{\rm max} =
    \begin{cases}
        M_{\rm peak}\, e^{\sigma^2 + 4\sigma} & \text{lognormal,} \\
        10^{\sigma} M_{\rm peak} & \text{power law.}
    \end{cases}
\end{equation}
This range contains $99.994$\% of the PBHs of the lognormal distribution, and all of those of the power law.
Since the PBH energy density per logarithmic mass interval peaks at the larger mass $M_{\rm peak}\, e^{2\sigma^2}$, the truncation discards a larger fraction of the energy density, which reaches approximately $2.3\%$ at $\sigma = 2$ and is much smaller for narrower distributions. All constraints on the PBH abundance shown in this work are evaluated for the same truncated distributions. For the truncated lognormal, the moments of the initial mass distribution are
\begin{equation}
\langle M_{\rm in}^{q}\rangle=M_{\rm peak}^{q}\,e^{(q+q^2/2)\sigma^2}\,
\frac{\Phi(4-q\sigma)-\Phi(-4-q\sigma)}{\Phi(4)-\Phi(-4)}\, ,
\label{eq:LN_moments}
\end{equation}
with $\Phi$ the standard normal cumulative distribution. The truncation factor is negligible for $q=1$, but reaches $\simeq0.5$ for $q=2$ at $\sigma=2$, since higher moments weight the heavy tail more strongly. Correspondingly, for $\sigma=2$ the production weight per logarithmic mass interval $M_{\rm in}^3f(M_{\rm in})$ peaks at the truncation edge, so that the yield in the hot and superradiant regimes, the onset of the superradiant dip and the recast BBN bound depend on the truncation; the corresponding results should therefore be read as illustrative.

The nodes $z_k$ and weights $w_k^{\rm GL}$ on $[-1,1]$, for $k = 1,\dots,N_{\rm bin}$, are mapped onto $[u_{\rm min}, u_{\rm max}] = [\log_{10}M_{\rm min}, \log_{10}M_{\rm max}]$ as
\begin{equation}
    u_k = \frac{u_{\rm max} - u_{\rm min}}{2}\, z_k + \frac{u_{\rm max} + u_{\rm min}}{2} \, ,
    \qquad
    \Delta_k = \frac{u_{\rm max} - u_{\rm min}}{2}\, w_k^{\rm GL} \, ,
\end{equation}
with $M_{k,{\rm in}} = 10^{u_k}$. In terms of $u$, the PBH number distribution reads $\mathcal{F}(u) = \ln(10)\, M f(M)$, and the normalized weights of the bins are
\begin{equation}
    p_k = \frac{\Delta_k\, \mathcal{F}(u_k)}{\sum_{l=1}^{N_{\rm bin}} \Delta_l\, \mathcal{F}(u_l)} \, ,
    \qquad \sum_{k=1}^{N_{\rm bin}} p_k = 1 \, ,
    \label{eq:GQ_weights}
\end{equation}
where the initial energy density fixed by $\beta$ is reproduced exactly by using the discrete mean $\langle M_{\rm in}\rangle=\sum_kp_kM_{k,{\rm in}}$ in $n_{\rm PBH}(t_{\rm in})=\beta\rho_{\rm rad}(t_{\rm in})/\langle M_{\rm in}\rangle$.

Neglecting possible mergers, the comoving number of PBHs in each bin is conserved, and the weights $p_k$ are constant in time. Each node follows its own trajectory $M_k(t)$, $a_{\star,k}(t)$, and population quantities are evaluated as $\int \d M_{\rm in}\, f(M_{\rm in})\, Q[M(t;M_{\rm in})] \simeq \sum_k p_k\, Q[M_k(t)]$, where $M(t;M_{\rm in})$ is the mass at time $t$ of a PBH of initial mass $M_{\rm in}$ and $Q$ denotes any
per-PBH quantity entering the Boltzmann equations, such as its mass or its Hawking and superradiant emission rates. Following each bin along its own trajectory, rather than evolving the distribution on a fixed mass grid, avoids reconstructing the time-dependent distribution of Eq.~\eqref{eq:dndM_t}, whose Jacobian is not known analytically once superradiance is included; we leave a semi-analytic derivation of the superradiance-modified Jacobian to future work.  Note that the relevant integrand is $f(M_{\rm in})\,Q[M(t;M_{\rm in})]$ rather than $f(M_{\rm in})$ alone, which is not smooth across the superradiant thresholds or the lifetime surface $t = t_{\rm ev}(M_{\rm in})$, so that the convergence of the rule must be checked numerically. We use $N_{\rm bin}=8$ for $\sigma=0.1$, $N_{\rm bin}=24$ for $\sigma=0.5$, $\sigma=1$ and the power-law distribution, and $N_{\rm bin}=48$ for $\sigma=2$. For $\sigma=2$ we have verified that increasing $N_{\rm bin}$ up to 126 changes $n_{\rm DM}$ by less than $20\%$.

\bibliographystyle{utphys}
\bibliography{bibliography}

@article{Cirelli:2024ssz,
    author = "Cirelli, Marco and Strumia, Alessandro and Zupan, Jure",
    title = "{Dark Matter}",
    eprint = "2406.01705",
    archivePrefix = "arXiv",
    primaryClass = "hep-ph",
    doi = "10.21468/SciPostPhysRev.1",
    month = "6",
    year = "2024"
}

@article{Bertone:2004pz,
    author = "Bertone, Gianfranco and Hooper, Dan and Silk, Joseph",
    title = "{Particle dark matter: Evidence, candidates and constraints}",
    eprint = "hep-ph/0404175",
    archivePrefix = "arXiv",
    reportNumber = "FERMILAB-PUB-04-047-A",
    doi = "10.1016/j.physrep.2004.08.031",
    journal = "Phys. Rept.",
    volume = "405",
    pages = "279--390",
    year = "2005"
}

@article{Planck:2018vyg,
    author = "Aghanim, N. and others",
    collaboration = "Planck",
    title = "{Planck 2018 results. VI. Cosmological parameters}",
    eprint = "1807.06209",
    archivePrefix = "arXiv",
    primaryClass = "astro-ph.CO",
    doi = "10.1051/0004-6361/201833910",
    journal = "Astron. Astrophys.",
    volume = "641",
    pages = "A6",
    year = "2020",
    note = "[Erratum: Astron.Astrophys. 652, C4 (2021)]"
}

@book{Byrnes:2025tji,
    editor = "Byrnes, Christian and Franciolini, Gabriele and Harada, Tomohiro and Pani, Paolo and Sasaki, Misao",
    title = "{Primordial Black Holes}",
    doi = "10.1007/978-981-97-8887-3",
    isbn = "978-981--978886-6, 978-981--978889-7, 978-981--978887-3",
    publisher = "Springer",
    series = "Springer Series in Astrophysics and Cosmology",
    year = "2025"
}

@article{Hawking:1971ei,
    author = "Hawking, Stephen",
    title = "{Gravitationally collapsed objects of very low mass}",
    doi = "10.1093/mnras/152.1.75",
    journal = "Mon. Not. Roy. Astron. Soc.",
    volume = "152",
    pages = "75",
    year = "1971"
}

@article{Carr:1974nx,
    author = "Carr, Bernard J. and Hawking, S. W.",
    title = "{Black holes in the early Universe}",
    doi = "10.1093/mnras/168.2.399",
    journal = "Mon. Not. Roy. Astron. Soc.",
    volume = "168",
    pages = "399--415",
    year = "1974"
}

@article{Carr:2021bzv,
    author = "Carr, Bernard and Kuhnel, Florian",
    title = "{Primordial black holes as dark matter candidates}",
    eprint = "2110.02821",
    archivePrefix = "arXiv",
    primaryClass = "astro-ph.CO",
    doi = "10.21468/SciPostPhysLectNotes.48",
    journal = "SciPost Phys. Lect. Notes",
    volume = "48",
    pages = "1",
    year = "2022"
}

@article{Green:2020jor,
    author = "Green, Anne M. and Kavanagh, Bradley J.",
    title = "{Primordial Black Holes as a dark matter candidate}",
    eprint = "2007.10722",
    archivePrefix = "arXiv",
    primaryClass = "astro-ph.CO",
    doi = "10.1088/1361-6471/abc534",
    journal = "J. Phys. G",
    volume = "48",
    number = "4",
    pages = "043001",
    year = "2021"
}

@article{Carr:2026hot,
    author = {Carr, Bernard and Iovino, Antonio J. and Perna, Gabriele and Vaskonen, Ville and Veerm{\"a}e, Hardi},
    title = "{Primordial black holes: constraints, potential evidence and prospects}",
    journal = {La Rivista del Nuovo Cimento},
    publisher = {Springer},
    year = {2026},
    month = {1},
    doi = {10.1007/s40766-026-00080-z},
    eprint = {2601.06024},
    archivePrefix = {arXiv},
    primaryClass = {astro-ph.CO}
}

@inbook{Escriva:2022duf,
    author = "Escriv{\`a}, Albert and Kuhnel, Florian and Tada, Yuichiro",
    editor = "Sedda, Manuel Arca and Bortolas, Elisa and Spera, Mario",
    title = "{Primordial Black Holes}",
    eprint = "2211.05767",
    archivePrefix = "arXiv",
    primaryClass = "astro-ph.CO",
    doi = "10.1016/B978-0-32-395636-9.00012-8",
    month = "11",
    year = "2022"
}

@article{Hawking:1974rv,
    author = "Hawking, S. W.",
    title = "{Black hole explosions}",
    doi = "10.1038/248030a0",
    journal = "Nature",
    volume = "248",
    pages = "30--31",
    year = "1974"
}

@article{Brito:2015oca,
    author = "Brito, Richard and Cardoso, Vitor and Pani, Paolo",
    title = "{Superradiance}: {New Frontiers in Black Hole
Physics}",
    eprint = "1501.06570",
    archivePrefix = "arXiv",
    primaryClass = "gr-qc",
    doi = "10.1007/978-3-319-19000-6",
    journal = "Lect. Notes Phys.",
    volume = "906",
    pages = "pp.1--237",
    year = "2015"
}

@article{Cardoso:2018tly,
    author = "Cardoso, Vitor and Dias, {\'O}scar J. C. and Hartnett, Gavin S. and Middleton, Matthew and Pani, Paolo and Santos, Jorge E.",
    title = "{Constraining the mass of dark photons and axion-like particles through black-hole superradiance}",
    eprint = "1801.01420",
    archivePrefix = "arXiv",
    primaryClass = "gr-qc",
    doi = "10.1088/1475-7516/2018/03/043",
    journal = "JCAP",
    volume = "03",
    pages = "043",
    year = "2018"
}

@article{Dolan:2007mj,
    author = "Dolan, Sam R.",
    title = "{Instability of the massive Klein-Gordon field on the Kerr spacetime}",
    eprint = "0705.2880",
    archivePrefix = "arXiv",
    primaryClass = "gr-qc",
    doi = "10.1103/PhysRevD.76.084001",
    journal = "Phys. Rev. D",
    volume = "76",
    pages = "084001",
    year = "2007"
}

@article{Detweiler:1980uk,
    author = "Detweiler, Steven L.",
    title = "{Klein-Gordon equation and rotating black holes}",
    doi = "10.1103/PhysRevD.22.2323",
    journal = "Phys. Rev. D",
    volume = "22",
    pages = "2323--2326",
    year = "1980"
}

@article{Frolov:2018ezx,
    author = "Frolov, Valeri P. and Krtou{\v{s}}, Pavel and Kubiz{\v{n}}{\'a}k, David and Santos, Jorge E.",
    title = "{Massive Vector Fields in Rotating Black-Hole Spacetimes: Separability and Quasinormal Modes}",
    eprint = "1804.00030",
    archivePrefix = "arXiv",
    primaryClass = "hep-th",
    doi = "10.1103/PhysRevLett.120.231103",
    journal = "Phys. Rev. Lett.",
    volume = "120",
    pages = "231103",
    year = "2018"
}

@article{Pani:2012bp,
    author = "Pani, Paolo and Cardoso, Vitor and Gualtieri, Leonardo and Berti, Emanuele and Ishibashi, Akihiro",
    title = "{Perturbations of slowly rotating black holes: massive vector fields in the Kerr metric}",
    eprint = "1209.0773",
    archivePrefix = "arXiv",
    primaryClass = "gr-qc",
    doi = "10.1103/PhysRevD.86.104017",
    journal = "Phys. Rev. D",
    volume = "86",
    pages = "104017",
    year = "2012"
}

@article{Brill:1972xj,
    author = "Brill, D. R. and Chrzanowski, P. L. and Martin Pereira, C. and Fackerell, E. D. and Ipser, J. R.",
    title = "{Solution of the scalar wave equation in a kerr background by separation of variables}",
    doi = "10.1103/PhysRevD.5.1913",
    journal = "Phys. Rev. D",
    volume = "5",
    pages = "1913--1915",
    year = "1972"
}

@article{Brito:2017zvb,
    author = "Brito, Richard and Ghosh, Shrobana and Barausse, Enrico and Berti, Emanuele and Cardoso, Vitor and Dvorkin, Irina and Klein, Antoine and Pani, Paolo",
    title = "{Gravitational wave searches for ultralight bosons with LIGO and LISA}",
    eprint = "1706.06311",
    archivePrefix = "arXiv",
    primaryClass = "gr-qc",
    doi = "10.1103/PhysRevD.96.064050",
    journal = "Phys. Rev. D",
    volume = "96",
    number = "6",
    pages = "064050",
    year = "2017"
}

@article{Siemonsen:2022ivj,
    author = "Siemonsen, Nils and Mondino, Cristina and Egana-Ugrinovic, Daniel and Huang, Junwu and Baryakhtar, Masha and East, William E.",
    title = "{Dark photon superradiance: Electrodynamics and multimessenger signals}",
    eprint = "2212.09772",
    archivePrefix = "arXiv",
    primaryClass = "astro-ph.HE",
    doi = "10.1103/PhysRevD.107.075025",
    journal = "Phys. Rev. D",
    volume = "107",
    number = "7",
    pages = "075025",
    year = "2023"
}

@article{Manno:2025dhw,
    author = "Manno, Marco and Montanino, Daniele",
    title = "{ALP production from light primordial black holes: The role of superradiance}",
    eprint = "2501.14589",
    archivePrefix = "arXiv",
    primaryClass = "astro-ph.CO",
    doi = "10.1103/jdsg-dhh4",
    journal = "Phys. Rev. D",
    volume = "111",
    number = "12",
    pages = "123544",
    year = "2025"
}

@article{Calza:2023rjt,
    author = "Calz{\`a}, Marco and Rosa, Jo{\~a}o G. and Serrano, Filipe",
    title = "{Primordial black hole superradiance and evaporation in the string axiverse}",
    eprint = "2306.09430",
    archivePrefix = "arXiv",
    primaryClass = "hep-ph",
    doi = "10.1007/JHEP05(2024)140",
    journal = "JHEP",
    volume = "05",
    pages = "140",
    year = "2024"
}

@article{Kannike:2017bxn,
    author = {Kannike, Kristjan and Marzola, Luca and Raidal, Martti and Veerm{\"a}e, Hardi},
    title = "{Single Field Double Inflation and Primordial Black Holes}",
    eprint = "1705.06225",
    archivePrefix = "arXiv",
    primaryClass = "astro-ph.CO",
    doi = "10.1088/1475-7516/2017/09/020",
    journal = "JCAP",
    volume = "09",
    pages = "020",
    year = "2017"
}

@article{Tada:2023pue,
    author = "Tada, Yuichiro and Yamada, Masaki",
    title = "{Primordial black hole formation in hybrid inflation}",
    eprint = "2304.01249",
    archivePrefix = "arXiv",
    primaryClass = "astro-ph.CO",
    reportNumber = "TU-1184",
    doi = "10.1103/PhysRevD.107.123539",
    journal = "Phys. Rev. D",
    volume = "107",
    number = "12",
    pages = "123539",
    year = "2023"
}

@article{Clesse:2015wea,
    author = "Clesse, S{\'e}bastien and Garc{\'\i}a-Bellido, Juan",
    title = "{Massive Primordial Black Holes from Hybrid Inflation as Dark Matter and the seeds of Galaxies}",
    eprint = "1501.07565",
    archivePrefix = "arXiv",
    primaryClass = "astro-ph.CO",
    doi = "10.1103/PhysRevD.92.023524",
    journal = "Phys. Rev. D",
    volume = "92",
    number = "2",
    pages = "023524",
    year = "2015"
}

@article{Kuhnel:2015vtw,
    author = {K{\"u}hnel, Florian and Rampf, Cornelius and Sandstad, Marit},
    title = "{Effects of Critical Collapse on Primordial Black-Hole Mass Spectra}",
    eprint = "1512.00488",
    archivePrefix = "arXiv",
    primaryClass = "astro-ph.CO",
    reportNumber = "NORDITA-2015-131",
    doi = "10.1140/epjc/s10052-016-3945-8",
    journal = "Eur. Phys. J. C",
    volume = "76",
    number = "2",
    pages = "93",
    year = "2016"
}

@article{Franciolini:2022tfm,
    author = "Franciolini, Gabriele and Musco, Ilia and Pani, Paolo and Urbano, Alfredo",
    title = "{From inflation to black hole mergers and back again: Gravitational-wave data-driven constraints on inflationary scenarios with a first-principle model of primordial black holes across the QCD epoch}",
    eprint = "2209.05959",
    archivePrefix = "arXiv",
    primaryClass = "astro-ph.CO",
    doi = "10.1103/PhysRevD.106.123526",
    journal = "Phys. Rev. D",
    volume = "106",
    number = "12",
    pages = "123526",
    year = "2022"
}

@article{Arbey:2026koc,
    author = "Arbey, Alexandre and Calz{\`a}, Marco and Malacher, L{\'e}a and Pedrotti, Davide and Perez-Gonzalez, Yuber F.",
    title = "{BlackHawk v3.0: Hawking radiation from regular black holes}",
    eprint = "2606.06355",
    archivePrefix = "arXiv",
    primaryClass = "gr-qc",
    doi = "10.1016/j.dark.2026.102407",
    journal = "Phys. Dark Univ.",
    volume = "53",
    pages = "102407",
    year = "2026"
}

@article{Arbey:2025dnc,
    author = "Arbey, Alexandre and Calz{\`a}, Marco and Perez-Gonzalez, Yuber F.",
    title = "{Gray-body factors: Method matters}",
    eprint = "2502.17240",
    archivePrefix = "arXiv",
    primaryClass = "gr-qc",
    doi = "10.1016/j.dark.2025.101903",
    journal = "Phys. Dark Univ.",
    volume = "48",
    pages = "101903",
    year = "2025"
}

@article{Baryakhtar:2017ngi,
    author = "Baryakhtar, Masha and Lasenby, Robert and Teo, Mae",
    title = "{Black Hole Superradiance Signatures of Ultralight Vectors}",
    eprint = "1704.05081",
    archivePrefix = "arXiv",
    primaryClass = "hep-ph",
    doi = "10.1103/PhysRevD.96.035019",
    journal = "Phys. Rev. D",
    volume = "96",
    number = "3",
    pages = "035019",
    year = "2017"
}

@article{Bernal:2022oha,
    author = "Bernal, Nicol{\'a}s and Perez-Gonzalez, Yuber F. and Xu, Yong",
    title = "{Superradiant production of heavy dark matter from primordial black holes}",
    eprint = "2205.11522",
    archivePrefix = "arXiv",
    primaryClass = "hep-ph",
    reportNumber = "PI/UAN-2022-717FT, IPPP/22/33",
    doi = "10.1103/PhysRevD.106.015020",
    journal = "Phys. Rev. D",
    volume = "106",
    number = "1",
    pages = "015020",
    year = "2022"
}

@article{Jia:2025vqn,
    author = "Jia, Nayun and Bao, Shou-Shan and Zhang, Chen and Zhang, Hong and Zhang, Xin",
    title = "{Superradiant dark matter production from primordial black holes: impact of multiple modes and gravitational wave emission}",
    eprint = "2504.18935",
    archivePrefix = "arXiv",
    primaryClass = "astro-ph.CO",
    doi = "10.1007/JHEP09(2025)195",
    journal = "JHEP",
    volume = "09",
    pages = "195",
    year = "2025"
}

@article{Cheek:2021cfe,
    author = "Cheek, Andrew and Heurtier, Lucien and Perez-Gonzalez, Yuber F. and Turner, Jessica",
    title = "{Primordial black hole evaporation and dark matter production. II. Interplay with the freeze-in or freeze-out mechanism}",
    eprint = "2107.00016",
    archivePrefix = "arXiv",
    primaryClass = "hep-ph",
    reportNumber = "FERMILAB-PUB-21-305-T, NUHEP-TH/21-07, CP3-21-42, IPPP/21/01",
    doi = "10.1103/PhysRevD.105.015023",
    journal = "Phys. Rev. D",
    volume = "105",
    number = "1",
    pages = "015023",
    year = "2022"
}

@article{Cheek:2021odj,
    author = "Cheek, Andrew and Heurtier, Lucien and Perez-Gonzalez, Yuber F. and Turner, Jessica",
    title = "{Primordial black hole evaporation and dark matter production. I. Solely Hawking radiation}",
    eprint = "2107.00013",
    archivePrefix = "arXiv",
    primaryClass = "hep-ph",
    reportNumber = "FERMILAB-PUB-21-304-T, NUHEP-TH/21-06, CP3-21-41, IPPP/21/02",
    doi = "10.1103/PhysRevD.105.015022",
    journal = "Phys. Rev. D",
    volume = "105",
    number = "1",
    pages = "015022",
    year = "2022"
}

@article{Bernal:2021yyb,
    author = "Bernal, Nicol{\'a}s and Hajkarim, Fazlollah and Xu, Yong",
    title = "{Axion Dark Matter in the Time of Primordial Black Holes}",
    eprint = "2107.13575",
    archivePrefix = "arXiv",
    primaryClass = "hep-ph",
    reportNumber = "PI/UAN-2021-694FT",
    doi = "10.1103/PhysRevD.104.075007",
    journal = "Phys. Rev. D",
    volume = "104",
    pages = "075007",
    year = "2021"
}

@article{Teukolsky:1972my,
    author = "Teukolsky, S. A.",
    title = "{Rotating black holes - separable wave equations for gravitational and electromagnetic perturbations}",
    reportNumber = "OAP-291",
    doi = "10.1103/PhysRevLett.29.1114",
    journal = "Phys. Rev. Lett.",
    volume = "29",
    pages = "1114--1118",
    year = "1972"
}

@article{Arvanitaki:2014wva,
    author = "Arvanitaki, Asimina and Baryakhtar, Masha and Huang, Xinlu",
    title = "{Discovering the QCD Axion with Black Holes and Gravitational Waves}",
    eprint = "1411.2263",
    archivePrefix = "arXiv",
    primaryClass = "hep-ph",
    doi = "10.1103/PhysRevD.91.084011",
    journal = "Phys. Rev. D",
    volume = "91",
    number = "8",
    pages = "084011",
    year = "2015"
}

@article{Ferraz:2020zgi,
    author = "Ferraz, Paulo B. and Kephart, Thomas W. and Rosa, Jo{\~a}o G.",
    title = "{Superradiant pion clouds around primordial black holes}",
    eprint = "2004.11303",
    archivePrefix = "arXiv",
    primaryClass = "gr-qc",
    doi = "10.1088/1475-7516/2022/07/026",
    journal = "JCAP",
    volume = "07",
    number = "07",
    pages = "026",
    year = "2022"
}

@article{DeRomeri:2025dwm,
    author = "De Romeri, Valentina and Donato, Fiorenza and Maurin, David and Stefanuto, Lorenzo and Tolino, Agnese",
    title = "{Antinuclei from primordial black holes}",
    eprint = "2505.04692",
    archivePrefix = "arXiv",
    primaryClass = "hep-ph",
    reportNumber = "CERN-TH-2025-096",
    doi = "10.1103/r6w9-vr6b",
    journal = "Phys. Rev. D",
    volume = "112",
    number = "2",
    pages = "023003",
    year = "2025"
}

@article{Mosbech:2022lfg,
    author = "Mosbech, Markus R. and Picker, Zachary S. C.",
    title = "{Effects of Hawking evaporation on PBH distributions}",
    eprint = "2203.05743",
    archivePrefix = "arXiv",
    primaryClass = "astro-ph.HE",
    doi = "10.21468/SciPostPhys.13.4.100",
    journal = "SciPost Phys.",
    volume = "13",
    number = "4",
    pages = "100",
    year = "2022"
}

@article{Green:2016xgy,
    author = "Green, Anne M.",
    title = "{Microlensing and dynamical constraints on primordial black hole dark matter with an extended mass function}",
    eprint = "1609.01143",
    archivePrefix = "arXiv",
    primaryClass = "astro-ph.CO",
    doi = "10.1103/PhysRevD.94.063530",
    journal = "Phys. Rev. D",
    volume = "94",
    number = "6",
    pages = "063530",
    year = "2016"
}

@article{Carr:2017jsz,
    author = {Carr, Bernard and Raidal, Martti and Tenkanen, Tommi and Vaskonen, Ville and Veerm{\"a}e, Hardi},
    title = "{Primordial black hole constraints for extended mass functions}",
    eprint = "1705.05567",
    archivePrefix = "arXiv",
    primaryClass = "astro-ph.CO",
    doi = "10.1103/PhysRevD.96.023514",
    journal = "Phys. Rev. D",
    volume = "96",
    number = "2",
    pages = "023514",
    year = "2017"
}

@article{Kuhnel:2017pwq,
    author = {K{\"u}hnel, Florian and Freese, Katherine},
    title = "{Constraints on Primordial Black Holes with Extended Mass Functions}",
    eprint = "1701.07223",
    archivePrefix = "arXiv",
    primaryClass = "astro-ph.CO",
    doi = "10.1103/PhysRevD.95.083508",
    journal = "Phys. Rev. D",
    volume = "95",
    number = "8",
    pages = "083508",
    year = "2017"
}

@article{Toghrai:2026qxh,
    author = "Toghrai, T. and Daassou, A. and Ouchhaine, Y. and Laassiri, H. and Benbrik, R.",
    title = "{Evaporation of Primordial Black Holes with Multimodal Mass and Extended Spin Distributions: Cosmological Imprints on the Effective Number of Relativistic Species}",
    eprint = "2608.10127",
    archivePrefix = "arXiv",
    primaryClass = "astro-ph.CO",
    month = "8",
    year = "2026"
}

@article{Cheek:2022mmy,
    author = "Cheek, Andrew and Heurtier, Lucien and Perez-Gonzalez, Yuber F. and Turner, Jessica",
    title = "{Evaporation of primordial black holes in the early Universe: Mass and spin distributions}",
    eprint = "2212.03878",
    archivePrefix = "arXiv",
    primaryClass = "hep-ph",
    reportNumber = "IPPP/22/79",
    doi = "10.1103/PhysRevD.108.015005",
    journal = "Phys. Rev. D",
    volume = "108",
    number = "1",
    pages = "015005",
    year = "2023"
}

@article{Jia:2026psi,
    author = "Jia, Nayun and Zhang, Chen and Zhang, Xin",
    title = "{Dark radiation from Kerr primordial black holes: the role of superradiance}",
    eprint = "2603.29790",
    archivePrefix = "arXiv",
    primaryClass = "astro-ph.CO",
    month = "3",
    year = "2026"
}

@article{Dolgov:1992pu,
    author = "Dolgov, Alexandre and Silk, Joseph",
    title = "{Baryon isocurvature fluctuations at small scales and baryonic dark matter}",
    reportNumber = "CFPA-TH-92-04",
    doi = "10.1103/PhysRevD.47.4244",
    journal = "Phys. Rev. D",
    volume = "47",
    pages = "4244--4255",
    year = "1993"
}

@article{Baumann:2019eav,
    author = "Baumann, Daniel and Chia, Horng Sheng and Stout, John and ter Haar, Lotte",
    title = "{The Spectra of Gravitational Atoms}",
    eprint = "1908.10370",
    archivePrefix = "arXiv",
    primaryClass = "gr-qc",
    doi = "10.1088/1475-7516/2019/12/006",
    journal = "JCAP",
    volume = "12",
    pages = "006",
    year = "2019"
}

@article{GQ_Golub,
 ISSN = {00255718, 10886842},
 URL = {http://www.jstor.org/stable/2004418},
 author = {Gene H. Golub and John H. Welsch},
 journal = {Mathematics of Computation},
 number = {106},
 pages = {221--s10},
 publisher = {American Mathematical Society},
 title = {Calculation of Gauss Quadrature Rules},
 urldate = {2026-08-17},
 volume = {23},
 year = {1969}
}

@book{StoerBulirsch2002,
  author    = {Stoer, J. and Bulirsch, R.},
  title     = {Introduction to Numerical Analysis},
  series    = {Texts in Applied Mathematics},
  volume    = {12},
  edition   = {3},
  publisher = {Springer},
  address   = {New York, NY},
  year      = {2002},
  doi       = {10.1007/978-0-387-21738-3},
  isbn      = {978-0-387-95452-3}
}

@article{Gorton:2024cdm,
    author = "Gorton, Matthew and Green, Anne M.",
    title = "{How open is the asteroid-mass primordial black hole window?}",
    eprint = "2403.03839",
    archivePrefix = "arXiv",
    primaryClass = "astro-ph.CO",
    doi = "10.21468/SciPostPhys.17.2.032",
    journal = "SciPost Phys.",
    volume = "17",
    number = "2",
    pages = "032",
    year = "2024"
}

@article{Bernal:2020ili,
    author = "Bernal, Nicol{\'a}s and Zapata, {\'O}scar",
    title = "{Gravitational dark matter production: primordial black holes and UV freeze-in}",
    eprint = "2011.02510",
    archivePrefix = "arXiv",
    primaryClass = "hep-ph",
    reportNumber = "PI/UAN-2020-682FT",
    doi = "10.1016/j.physletb.2021.136129",
    journal = "Phys. Lett. B",
    volume = "815",
    pages = "136129",
    year = "2021"
}

@article{Bernal:2018qlk,
    author = "Bernal, Nicol{\'a}s and Dutra, Ma{\'\i}ra and Mambrini, Yann and Olive, Keith and Peloso, Marco and Pierre, Mathias",
    title = "{Spin-2 Portal Dark Matter}",
    eprint = "1803.01866",
    archivePrefix = "arXiv",
    primaryClass = "hep-ph",
    doi = "10.1103/PhysRevD.97.115020",
    journal = "Phys. Rev. D",
    volume = "97",
    number = "11",
    pages = "115020",
    year = "2018"
}

@article{Garny:2015sjg,
    author = "Garny, Mathias and Sandora, McCullen and Sloth, Martin S.",
    title = "{Planckian Interacting Massive Particles as Dark Matter}",
    eprint = "1511.03278",
    archivePrefix = "arXiv",
    primaryClass = "hep-ph",
    reportNumber = "CERN-PH-TH-2015-264",
    doi = "10.1103/PhysRevLett.116.101302",
    journal = "Phys. Rev. Lett.",
    volume = "116",
    number = "10",
    pages = "101302",
    year = "2016"
}

@article{Tang:2017hvq,
    author = "Tang, Yong and Wu, Yue-Liang",
    title = "{On Thermal Gravitational Contribution to Particle Production and Dark Matter}",
    eprint = "1708.05138",
    archivePrefix = "arXiv",
    primaryClass = "hep-ph",
    reportNumber = "UT-17-27",
    doi = "10.1016/j.physletb.2017.10.034",
    journal = "Phys. Lett. B",
    volume = "774",
    pages = "676--681",
    year = "2017"
}

@article{Carr:1975qj,
    author = "Carr, Bernard J.",
    title = "{The Primordial black hole mass spectrum}",
    doi = "10.1086/153853",
    journal = "Astrophys. J.",
    volume = "201",
    pages = "1--19",
    year = "1975"
}

@article{March-Russell:2022zll,
    author = "March-Russell, John and Rosa, Jo{\~a}o G.",
    title = "{Micro-Bose or Proca dark matter stars from black hole superradiance}",
    eprint = "2205.15277",
    archivePrefix = "arXiv",
    primaryClass = "gr-qc",
    doi = "10.1103/rwn4-8ywh",
    journal = "Phys. Rev. D",
    volume = "113",
    number = "10",
    pages = "L101304",
    year = "2026"
}

@article{Ghoshal:2023fno,
    author = "Ghoshal, Anish and Perez-Gonzalez, Yuber F. and Turner, Jessica",
    title = "{Superradiant leptogenesis}",
    eprint = "2312.06768",
    archivePrefix = "arXiv",
    primaryClass = "hep-ph",
    reportNumber = "IPPP/23/78",
    doi = "10.1007/JHEP02(2024)113",
    journal = "JHEP",
    volume = "02",
    pages = "113",
    year = "2024"
}

@article{Granelli:2020pim,
    author = "Granelli, Alessandro and Moffat, Kristian and Perez-Gonzalez, Yuber F. and Schulz, Holger and Turner, Jessica",
    title = "{ULYSSES: Universal LeptogeneSiS Equation Solver}",
    eprint = "2007.09150",
    archivePrefix = "arXiv",
    primaryClass = "hep-ph",
    reportNumber = "FERMILAB-PUB-20-275-T, SISSA 17/2020/FISI, IPPP/20/30",
    doi = "10.1016/j.cpc.2020.107813",
    journal = "Comput. Phys. Commun.",
    volume = "262",
    pages = "107813",
    year = "2021"
}

@article{Calza:2026dpr,
    author = "Calz{\`a}, Marco and Faria, Miguel and Perez-Gonzalez, Yuber F. and Rosa, Jo{\~a}o G.",
    title = "{Hawking emission of massive vector fields by Kerr black holes}",
    eprint = "2607.18395",
    archivePrefix = "arXiv",
    primaryClass = "gr-qc",
    month = "7",
    year = "2026"
}

@article{Page:1976ki,
    author = "Page, Don N.",
    title = "{Particle Emission Rates from a Black Hole. 2. Massless Particles from a Rotating Hole}",
    doi = "10.1103/PhysRevD.14.3260",
    journal = "Phys. Rev. D",
    volume = "14",
    pages = "3260--3273",
    year = "1976"
}

@article{Taylor:1998dk,
    author = "Taylor, Brett E. and Chambers, Chris M. and Hiscock, William A.",
    title = "{Evaporation of a Kerr black hole by emission of scalar and higher spin particles}",
    eprint = "gr-qc/9801044",
    archivePrefix = "arXiv",
    reportNumber = "MSUPHY-97-09",
    doi = "10.1103/PhysRevD.58.044012",
    journal = "Phys. Rev. D",
    volume = "58",
    pages = "044012",
    year = "1998"
}

@article{Fishbach:2017dwv,
    author = "Fishbach, Maya and Holz, Daniel E. and Farr, Ben",
    title = "{Are LIGO's Black Holes Made From Smaller Black Holes?}",
    eprint = "1703.06869",
    archivePrefix = "arXiv",
    primaryClass = "astro-ph.HE",
    doi = "10.3847/2041-8213/aa7045",
    journal = "Astrophys. J. Lett.",
    volume = "840",
    number = "2",
    pages = "L24",
    year = "2017"
}

@article{Hofmann:2016yih,
    author = "Hofmann, Fabian and Barausse, Enrico and Rezzolla, Luciano",
    title = "{The final spin from binary black holes in quasi-circular orbits}",
    eprint = "1605.01938",
    archivePrefix = "arXiv",
    primaryClass = "gr-qc",
    doi = "10.3847/2041-8205/825/2/L19",
    journal = "Astrophys. J. Lett.",
    volume = "825",
    number = "2",
    pages = "L19",
    year = "2016"
}

@article{Gerosa:2017kvu,
    author = "Gerosa, Davide and Berti, Emanuele",
    title = "{Are merging black holes born from stellar collapse or previous mergers?}",
    eprint = "1703.06223",
    archivePrefix = "arXiv",
    primaryClass = "gr-qc",
    doi = "10.1103/PhysRevD.95.124046",
    journal = "Phys. Rev. D",
    volume = "95",
    number = "12",
    pages = "124046",
    year = "2017"
}

@article{Mirbabayi:2019uph,
    author = "Mirbabayi, Mehrdad and Gruzinov, Andrei and Nore{\~n}a, Jorge",
    title = "{Spin of Primordial Black Holes}",
    eprint = "1901.05963",
    archivePrefix = "arXiv",
    primaryClass = "astro-ph.CO",
    doi = "10.1088/1475-7516/2020/03/017",
    journal = "JCAP",
    volume = "03",
    pages = "017",
    year = "2020"
}

@article{Chiba:2017rvs,
    author = "Chiba, Takeshi and Yokoyama, Shuichiro",
    title = "{Spin Distribution of Primordial Black Holes}",
    eprint = "1704.06573",
    archivePrefix = "arXiv",
    primaryClass = "gr-qc",
    reportNumber = "RUP-17-5",
    doi = "10.1093/ptep/ptx087",
    journal = "PTEP",
    volume = "2017",
    number = "8",
    pages = "083E01",
    year = "2017"
}

@article{DeLuca:2019buf,
    author = "De Luca, V. and Desjacques, V. and Franciolini, G. and Malhotra, A. and Riotto, A.",
    title = "{The initial spin probability distribution of primordial black holes}",
    eprint = "1903.01179",
    archivePrefix = "arXiv",
    primaryClass = "astro-ph.CO",
    doi = "10.1088/1475-7516/2019/05/018",
    journal = "JCAP",
    volume = "05",
    pages = "018",
    year = "2019"
}

@article{Harada:2017fjm,
    author = "Harada, Tomohiro and Yoo, Chul-Moon and Kohri, Kazunori and Nakao, Ken-Ichi",
    title = "{Spins of primordial black holes formed in the matter-dominated phase of the Universe}",
    eprint = "1707.03595",
    archivePrefix = "arXiv",
    primaryClass = "gr-qc",
    reportNumber = "KEK-COSMO-206, RUP-17-12, KEK-Cosmo-206, KEK-TH-1987, OCU-PHYS-466, AP-GR-139",
    doi = "10.1103/PhysRevD.96.083517",
    journal = "Phys. Rev. D",
    volume = "96",
    number = "8",
    pages = "083517",
    year = "2017",
    note = "[Erratum: Phys.Rev.D 99, 069904 (2019)]"
}

@article{Harada:2020pzb,
    author = "Harada, Tomohiro and Yoo, Chul-Moon and Kohri, Kazunori and Koga, Yasutaka and Monobe, Takeru",
    title = "{Spins of primordial black holes formed in the radiation-dominated phase of the universe: first-order effect}",
    eprint = "2011.00710",
    archivePrefix = "arXiv",
    primaryClass = "astro-ph.CO",
    reportNumber = "RUP-20-31, KEK-TH-2269, KEK-Cosmo-0264",
    doi = "10.3847/1538-4357/abd9b9",
    journal = "Astrophys. J.",
    volume = "908",
    number = "2",
    pages = "140",
    year = "2021"
}

@article{Hooper:2020evu,
    author = "Hooper, Dan and Krnjaic, Gordan and March-Russell, John and McDermott, Samuel D. and Petrossian-Byrne, Rudin",
    title = "{Hot Gravitons and Gravitational Waves From Kerr Black Holes in the Early Universe}",
    eprint = "2004.00618",
    archivePrefix = "arXiv",
    primaryClass = "astro-ph.CO",
    reportNumber = "FERMILAB-PUB-20-125-A-T",
    month = "4",
    year = "2020"
}

@article{Chianese:2020yjo,
    author = "Chianese, Marco and Fu, Bowen and King, Stephen F.",
    title = "{Impact of Higgs portal on gravity-mediated production of superheavy dark matter}",
    eprint = "2003.07366",
    archivePrefix = "arXiv",
    primaryClass = "hep-ph",
    doi = "10.1088/1475-7516/2020/06/019",
    journal = "JCAP",
    volume = "06",
    pages = "019",
    year = "2020"
}

@article{He:2026neq,
    author = "He, Xin-Chen and Ma, Xiao-Han and Sasaki, Misao and Takhistov, Volodymyr",
    title = "{Universal Suppression of Gravitational Waves from Black Hole Evaporation Dynamics}",
    eprint = "2606.09804",
    archivePrefix = "arXiv",
    primaryClass = "astro-ph.CO",
    reportNumber = "YITP-26-58, KEK-QUP-2026-0010, KEK-TH-2844",
    month = "6",
    year = "2026"
}

@article{Domenech:2020ssp,
    author = "Dom{\`e}nech, Guillem and Lin, Chunshan and Sasaki, Misao",
    title = "{Gravitational wave constraints on the primordial black hole dominated early universe}",
    eprint = "2012.08151",
    archivePrefix = "arXiv",
    primaryClass = "gr-qc",
    reportNumber = "YITP-20-156",
    doi = "10.1088/1475-7516/2021/04/062",
    journal = "JCAP",
    volume = "04",
    pages = "062",
    year = "2021",
    note = "[Erratum: JCAP 11, E01 (2021)]"
}

@article{Papanikolaou:2022chm,
    author = "Papanikolaou, Theodoros",
    title = "{Gravitational waves induced from primordial black hole fluctuations: the~effect of an extended mass function}",
    eprint = "2207.11041",
    archivePrefix = "arXiv",
    primaryClass = "astro-ph.CO",
    doi = "10.1088/1475-7516/2022/10/089",
    journal = "JCAP",
    volume = "10",
    pages = "089",
    year = "2022"
}

@article{ParticleDataGroup:2026mpi,
    author = "Takahashi, F. and others",
    collaboration = "Particle Data Group",
    title = "{Review of Particle Physics}",
    doi = "10.1142/s0217751x26300115",
    journal = "Int. J. Mod. Phys. A",
    volume = "41",
    number = "22",
    pages = "2630011",
    year = "2026"
}

@article{Planck:2018jri,
    author = "Akrami, Y. and others",
    collaboration = "Planck",
    title = "{Planck 2018 results. X. Constraints on inflation}",
    eprint = "1807.06211",
    archivePrefix = "arXiv",
    primaryClass = "astro-ph.CO",
    doi = "10.1051/0004-6361/201833887",
    journal = "Astron. Astrophys.",
    volume = "641",
    pages = "A10",
    year = "2020"
}

@article{Carr:2020gox,
    author = "Carr, Bernard and Kohri, Kazunori and Sendouda, Yuuiti and Yokoyama, Jun'ichi",
    title = "{Constraints on primordial black holes}",
    eprint = "2002.12778",
    archivePrefix = "arXiv",
    primaryClass = "astro-ph.CO",
    reportNumber = "RESCEU-03/20; KEK-Cosmo-249; KEK-TH-2199; IPMU20-0024",
    doi = "10.1088/1361-6633/ac1e31",
    journal = "Rept. Prog. Phys.",
    volume = "84",
    number = "11",
    pages = "116902",
    year = "2021"
}

@article{Chung:1998zb,
    author = {Chung, Daniel J. H. and Kolb, Edward W. and Riotto, Antonio},
    title = {Superheavy dark matter},
    journal = {Phys. Rev. D},
    volume = {59},
    pages = {023501},
    year = {1999},
    doi = {10.1103/PhysRevD.59.023501},
    eprint = {hep-ph/9802238},
    archivePrefix = {arXiv}
}

@article{Kolb:2023ydq,
    author = {Kolb, Edward W. and Long, Andrew J.},
    title = {Cosmological gravitational particle production and its implications for cosmological relics},
    journal = {Rev. Mod. Phys.},
    volume = {96},
    pages = {045005},
    year = {2024},
    doi = {10.1103/RevModPhys.96.045005},
    eprint = {2312.09042},
    archivePrefix = {arXiv},
    primaryClass = {astro-ph.CO}
}

@article{Lennon:2017tqq,
    author = {Lennon, Olivier and March-Russell, John and Petrossian-Byrne, Rudin and Tillim, Hannah},
    title = {Black hole genesis of dark matter},
    journal = {JCAP},
    volume = {04},
    pages = {009},
    year = {2018},
    doi = {10.1088/1475-7516/2018/04/009},
    eprint = {1712.07664},
    archivePrefix = {arXiv},
    primaryClass = {hep-ph}
}

@article{Hooper:2019gtx,
    author = {Hooper, Dan and Krnjaic, Gordan and McDermott, Samuel D.},
    title = {Dark radiation and superheavy dark matter from black hole domination},
    journal = {JHEP},
    volume = {08},
    pages = {001},
    year = {2019},
    doi = {10.1007/JHEP08(2019)001},
    eprint = {1905.01301},
    archivePrefix = {arXiv},
    primaryClass = {hep-ph}
}

@article{Baldes:2020nuv,
    author = {Baldes, Iason and Decant, Quentin and Hooper, Deanna C. and Lopez-Honorez, Laura},
    title = {Non-cold dark matter from primordial black hole evaporation},
    journal = {JCAP},
    volume = {08},
    pages = {045},
    year = {2020},
    doi = {10.1088/1475-7516/2020/08/045},
    eprint = {2004.14773},
    archivePrefix = {arXiv},
    primaryClass = {astro-ph.CO}
}

@article{Gondolo:2020uqv,
    author = {Gondolo, Paolo and Sandick, Pearl and Shams Es Haghi, Barmak},
    title = {Effects of primordial black holes on dark matter models},
    journal = {Phys. Rev. D},
    volume = {102},
    pages = {095018},
    year = {2020},
    doi = {10.1103/PhysRevD.102.095018},
    eprint = {2009.02424},
    archivePrefix = {arXiv},
    primaryClass = {hep-ph}
}

@article{Bernal:2020bjf,
    author = {Bernal, Nicol{\'a}s and Zapata, {\'O}scar},
    title = {Dark matter in the time of primordial black holes},
    journal = {JCAP},
    volume = {03},
    pages = {015},
    year = {2021},
    doi = {10.1088/1475-7516/2021/03/015},
    eprint = {2011.12306},
    archivePrefix = {arXiv},
    primaryClass = {astro-ph.CO}
}

@article{Masina:2021zpu,
    author = {Masina, Isabella},
    title = {Dark matter and dark radiation from evaporating {Kerr} primordial black holes},
    journal = {Grav. Cosmol.},
    volume = {27},
    pages = {315--330},
    year = {2021},
    eprint = {2103.13825},
    archivePrefix = {arXiv},
    primaryClass = {gr-qc}
}

@article{Zeldovich:1971,
    author = {Zel'dovich, Ya. B.},
    title = {Generation of waves by a rotating body},
    journal = {JETP Lett.},
    volume = {14},
    pages = {180--181},
    year = {1971}
}

@article{Starobinsky:1973,
    author = {Starobinsky, A. A.},
    title = {Amplification of waves during reflection from a rotating black hole},
    journal = {Sov. Phys. JETP},
    volume = {37},
    pages = {28--32},
    year = {1973}
}

@article{Teukolsky:1974yv,
    author = {Teukolsky, Saul A. and Press, William H.},
    title = {Perturbations of a rotating black hole. {III}. Interaction of the hole with gravitational and electromagnetic radiation},
    journal = {Astrophys. J.},
    volume = {193},
    pages = {443--461},
    year = {1974},
    doi = {10.1086/153180}
}

@article{Saikawa:2020swg,
    author = {Saikawa, Ken'ichi and Shirai, Satoshi},
    title = {Precise {WIMP} dark matter abundance and {Standard Model} thermodynamics},
    journal = {JCAP},
    volume = {08},
    pages = {011},
    year = {2020},
    doi = {10.1088/1475-7516/2020/08/011},
    eprint = {2005.03544},
    archivePrefix = {arXiv},
    primaryClass = {hep-ph}
}

@article{Brito:2014wla,
    author = "Brito, Richard and Cardoso, Vitor and Pani, Paolo",
    title = "{Black holes as particle detectors: evolution of superradiant instabilities}",
    eprint = "1411.0686",
    archivePrefix = "arXiv",
    primaryClass = "gr-qc",
    doi = "10.1088/0264-9381/32/13/134001",
    journal = "Class. Quant. Grav.",
    volume = "32",
    number = "13",
    pages = "134001",
    year = "2015"
}

@article{Hawking:1975vcx,
    author = "Hawking, S. W.",
    editor = "Gibbons, G. W. and Hawking, S. W.",
    title = "{Particle Creation by Black Holes}",
    doi = "10.1007/BF02345020",
    journal = "Commun. Math. Phys.",
    volume = "43",
    pages = "199--220",
    year = "1975",
    note = "[Erratum: Commun.Math.Phys. 46, 206 (1976)]"
}

@article{Perez-Gonzalez:2020vnz,
    author = "Perez-Gonzalez, Yuber F. and Turner, Jessica",
    title = "{Assessing the tension between a black hole dominated early universe and leptogenesis}",
    eprint = "2010.03565",
    archivePrefix = "arXiv",
    primaryClass = "hep-ph",
    reportNumber = "FERMILAB-PUB-20-528-T, NUHEP-TH/20-10, IPPP/20/46",
    doi = "10.1103/PhysRevD.104.103021",
    journal = "Phys. Rev. D",
    volume = "104",
    number = "10",
    pages = "103021",
    year = "2021"
}

@article{Flores:2021tmc,
    author = "Flores, Marcos M. and Kusenko, Alexander",
    title = "{Spins of primordial black holes formed in different cosmological scenarios}",
    eprint = "2106.03237",
    archivePrefix = "arXiv",
    primaryClass = "astro-ph.CO",
    reportNumber = "IPMU21-0038",
    doi = "10.1103/PhysRevD.104.063008",
    journal = "Phys. Rev. D",
    volume = "104",
    number = "6",
    pages = "063008",
    year = "2021"
}

@article{Eroshenko:2021sez,
    author = "Eroshenko, Yu. N.",
    title = "{Spin of primordial black holes in the model with collapsing domain walls}",
    eprint = "2111.03403",
    archivePrefix = "arXiv",
    primaryClass = "astro-ph.CO",
    doi = "10.1088/1475-7516/2021/12/041",
    journal = "JCAP",
    volume = "12",
    number = "12",
    pages = "041",
    year = "2021"
}

@article{He:2019cdb,
    author = "He, Minxi and Suyama, Teruaki",
    title = "{Formation threshold of rotating primordial black holes}",
    eprint = "1906.10987",
    archivePrefix = "arXiv",
    primaryClass = "astro-ph.CO",
    reportNumber = "RESCEU-10/19",
    doi = "10.1103/PhysRevD.100.063520",
    journal = "Phys. Rev. D",
    volume = "100",
    number = "6",
    pages = "063520",
    year = "2019"
}
\end{document}